\documentclass[a4paper,11pt]{article}
\usepackage[T1]{fontenc}
\usepackage{lmodern}
\usepackage{xcolor}
\usepackage{jheppub}
\usepackage{amsthm,mathtools,booktabs,microtype,tikz}
\usetikzlibrary{arrows.meta}

\hypersetup{
  pdfauthor={Moshe Rozali},
  pdfsubject={Four-graviton scattering in finite-N Matrix theory and rotations of the low-energy amplitude at large N},
  pdftitle={Low-energy graviton scattering in Matrix theory — Locality, crossing symmetry and full rotational invariance}
}
\definecolor{ink}{RGB}{21,48,71}
\definecolor{teal}{RGB}{0,99,102}
\allowdisplaybreaks[1]
\hypersetup{bookmarksdepth=3}
\renewcommand{\beforetochook}{\pagestyle{myplain}\pagenumbering{roman}%
  \begingroup\linespread{1}\small}
\renewcommand{\afterTocRuleSpace}{\clearpage\endgroup}

\newcommand{\ii}{\mathrm i}
\newcommand{\dd}{\mathrm d}
\newcommand{\one}{\mathbf 1}
\newcommand{\spin}{\operatorname{Spin}}
\newcommand{\tr}{\operatorname{tr}}
\newcommand{\ord}{\mathcal O}
\newcommand{\partr}{\mathcal P}
\newcommand{\LL}{\mathcal L}

\newcommand{\ar}[1]{\href{https://arxiv.org/abs/#1}{arXiv\thinspace #1}}
\newcommand{\sph}{\mathbb S}

\newcommand{\norm}[1]{\lVert#1\rVert}
\newcommand{\pair}[2]{\langle\!\langle #1,#2\rangle\!\rangle}

\preprint{18 December 2026}
\newcommand{\papersubtitle}[1]{\\[.18em]\resizebox{\linewidth}{!}{\large\sffamily\mdseries #1}}
\title{Low-energy graviton scattering in Matrix theory\papersubtitle{Locality, crossing symmetry and full rotational invariance}}
\author{Moshe Rozali}
\affiliation{Department of Physics and Astronomy, University of British Columbia,\\
Vancouver, BC V6T 1Z1, Canada}
\emailAdd{rozali@physics.ubc.ca}
\abstract{We calculate the complete leading low-energy amplitude for two-graviton scattering with arbitrary longitudinal momentum transfer in BFSS Matrix theory. To this end, we develop a general formalism for two-graviton scattering at arbitrary energies. Supersymmetry relates all graviton splitting amplitudes to a single universal gravitational coupling. Despite the gapless continuum in Matrix theory, we show how constituent exchange gives rise to a local gravitational description in terms of light-cone perturbation theory. We reproduce the tree-level amplitude of eleven-dimensional supergravity, including its absolute normalization, at every finite $N$. Gravitational crossing symmetry emerges already at finite $N$. Taking $N$ large after the low-energy limit, we recover full spatial rotational invariance of the leading amplitude.}
\begin{document}
\maketitle

\section{Introduction and summary}\label{sec:intro}
Banks, Fischler, Shenker and Susskind (BFSS) \cite{bfss} conjectured that the large-$N$ limit of the supersymmetric quantum mechanics of $N$ D0-branes describes uncompactified M-theory. Susskind \cite{susskind} proposed that at finite $N$ the same quantum mechanics describes a sector of M-theory in discrete light-cone quantization (DLCQ). This research program can provide a complete microscopic description of an interacting higher-dimensional theory of quantum gravity. Alas, the ambition of these proposals is matched by the technical difficulty of meaningfully testing them. With the increasing sophistication of AI tools, this seems a good time to revisit this program.

Here we consider $2\to2$ graviton scattering in Matrix theory at finite $N$ and subsequently investigate the large-$N$ limit of the leading low-energy amplitude\footnote{In \hyperref[par:decomp]{Section~\ref*{sec:discussion}} we discuss the open question of whether the low-energy and decompactification limits commute.}. In the framework of BFSS Matrix theory, pointlike particles, Feynman diagrams with local interaction vertices and the perturbative expansion of eleven-dimensional supergravity must all emerge from the underlying matrix quantum mechanics. We expect this description to break down in the quantum gravitational regime. Exactly how it breaks down remains a deep mystery in quantum gravity, but first we must understand precisely how this description emerges at low energies.

In Matrix theory the null coordinate $x^-$ has period $2\pi R_-$ and the total longitudinal momentum is $P^+=N/R_-$, while the nine transverse coordinates are $N\times N$ matrices. A graviton carrying $a$ units of longitudinal momentum, $p^+=a/R_-$, is described by an $a\times a$ block of each matrix. We call $a$ the rank of the graviton. For $a>1$, the internal degrees of freedom of this block are in the threshold bound state of $a$ D0-branes.
In our scattering experiment, the incoming ranks $I=(a,b)$ and outgoing ranks $F=(a',b')$ are unordered partitions of $N=a+b=a'+b'$. We refer to scattering as \emph{elastic} if $F=I$ and \emph{inelastic} if $F\ne I$. At each finite $N$ we calculate the leading low-energy amplitude for both elastic and inelastic scattering, for every allowed longitudinal momentum transfer.

Inelastic scattering is possible even at large distances because the internal wave function of a composite graviton has a tail extending to arbitrarily large separations of its constituents. As proposed by Lin and Yin~\cite{ly}, when a graviton splits into two widely separated \emph{daughter gravitons}, its wave function factorizes at leading order into their internal wave functions, the ground-state wave function of the strings stretched between them, and a wave function for their relative motion. In inelastic scattering, one of the daughter gravitons carries the transferred longitudinal momentum and binds to the other incoming graviton. The same three gravitons can occur in the tails of both the incoming and outgoing wave functions, with a different pair forming a bound state in each asymptotic regime. We call this physical picture \emph{constituent exchange} and develop it in some detail in this paper.
In the rest of the introduction we describe the strategy of our calculation and our main results.

\paragraph{Supersymmetry and graviton splitting.}
\looseness=-1
For given ranks and energy, supersymmetry fixes the polarization dependence of the amplitude up to a single scalar function of the scattering angle, as we show in Section~\ref{sec:spin}. To exploit this constraint we take two different sums over polarizations, the trace and supertrace over the relative supergraviton multiplet. Eliminating the common scalar function gives a relation between the two sums, a supersymmetric Ward identity. Our central observation is that, in inelastic scattering, this relation determines the complete leading low-energy amplitude from the partial waves with orbital angular momentum $\ell\geq 3$.
Happily, these are precisely the waves for which the centrifugal barrier suppresses short-distance contributions (Section~\ref{sec:scales}). This explains why we can calculate the leading inelastic amplitude without knowing the bound-state wave functions at short distances.

Supersymmetry further fixes the normalization of these tails in terms of the known long-range interaction proportional to $v^4/r^7$~\cite{bfss}, as we show in Section~\ref{sec:ward}. To appreciate the basic idea, consider elastic scattering of a D0-brane from a rank-$A$ graviton (Fig.~\ref{fig:elastic}). The brane can scatter through the long-range interaction or replace one of the graviton's constituents. Crucially, neither contribution separately has the polarization dependence required by supersymmetry. Imposing supersymmetry on their sum fixes the magnitude of the splitting amplitude in terms of the coefficient of the long-range interaction.

Applying the same logic to inelastic scattering, we determine all the \emph{splitting amplitudes}, for arbitrary distributions of the longitudinal momentum between the two daughter gravitons. The $t$- and $u$-channel exchanges connect the same asymptotic states but involve different splitting amplitudes (see an example in Fig.~\ref{fig:routes}(a,b)). Supersymmetry fixes their relative weight, allowing us to determine the splitting amplitudes recursively, including their relative phases. In fact, assuming each composite graviton has at least one nonzero splitting amplitude, inelastic scattering alone fixes all the splitting amplitudes in terms of a \emph{single universal gravitational coupling} (Section~\ref{sec:recursion}).

\begingroup\linespread{1}\selectfont
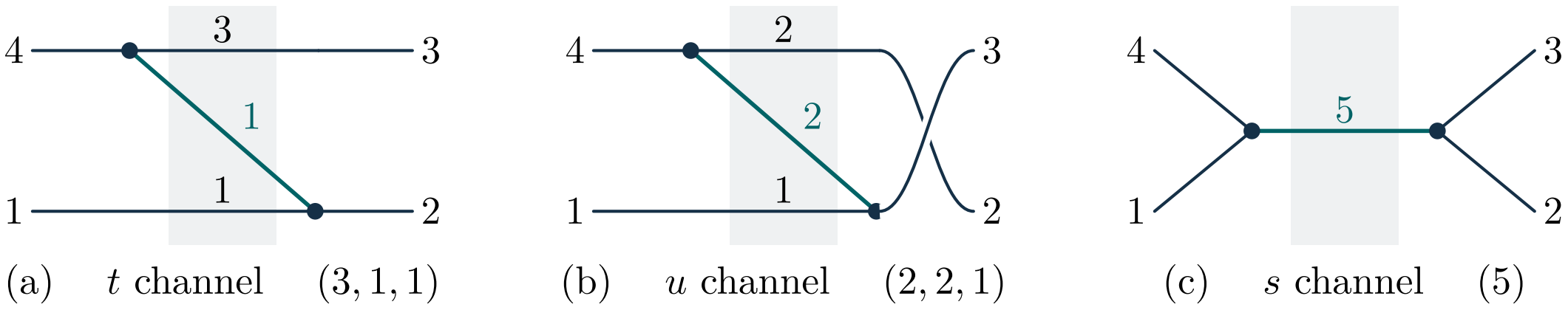
\begin{figure}[htbp]
\centering
\begin{tikzpicture}[x=1cm,y=1cm,font=\small,
    leg/.style={draw=ink,line width=.78pt,line cap=round,line join=round},
    vertex/.style={circle,fill=ink,inner sep=1.5pt},
    internal/.style={leg,draw=teal,line width=1.05pt},
    rank/.style={inner sep=2pt}]
\foreach \offset/\panel/\channel/\state in
  {0/a/t/{3,1,1},5.02/b/u/{2,2,1},10.04/c/s/{5}}{
\begin{scope}[shift={(\offset,0)}]
\fill[ink!7] (1.22,-1.02) rectangle (2.18,1.12);
\node[rank,left] at (0,.72) {$4$};
\node[rank,left] at (0,-.72) {$1$};
\node[rank,right] at (3.4,.72) {$3$};
\node[rank,right] at (3.4,-.72) {$2$};
\node at (1.7,-1.37) {(\panel) \quad $\channel$ channel \quad $(\state)$};
\end{scope}}
\foreach \offset/\remain/\transfer in {0/3/1,5.02/2/2}{
\begin{scope}[shift={(\offset,0)}]
\draw[leg] (0,.72) -- (2.56,.72);
\draw[leg] (0,-.72) -- (2.56,-.72);
\draw[internal] (.87,.72)--(2.53,-.72);
\node[vertex] at (.87,.72) {};
\node[vertex] at (2.53,-.72) {};
\node[rank,above] at (1.7,.72) {$\remain$};
\node[rank,text=teal] at (1.96,.13) {$\transfer$};
\node[rank,above] at (1.7,-.72) {$1$};
\ifnum\transfer=1
  \draw[leg] (2.56,.72)--(3.4,.72);
  \draw[leg] (2.56,-.72)--(3.4,-.72);
\else
  \draw[leg] (2.56,.72) .. controls (2.91,.72) and (3.05,-.72) .. (3.4,-.72);
  \draw[leg,preaction={draw=white,line width=3.6pt}]
      (2.56,-.72) .. controls (2.91,-.72) and (3.05,.72) .. (3.4,.72);
\fi
\end{scope}}
\begin{scope}[shift={(10.04,0)}]
\draw[leg] (0,.72)--(.87,0)--(0,-.72);
\draw[internal] (.87,0)--(2.53,0);
\draw[leg] (3.4,.72)--(2.53,0)--(3.4,-.72);
\node[vertex] at (.87,0) {};
\node[vertex] at (2.53,0) {};
\node[rank,above,text=teal] at (1.7,0) {$5$};
\end{scope}
\end{tikzpicture}
\caption{Intermediate states in $(4,1)\to(3,2)$ scattering at $N=5$. Light-cone time runs from left to right. The numbers give longitudinal momenta in D0-brane units. In (a) and (b) splitting precedes fusion, and the shaded time slice represents an intermediate state of three gravitons. The two exchanges transfer one and two units of longitudinal momentum, respectively. In (c) the intermediate state in the $s$ channel is a single rank-five graviton (Section~\ref{sec:singlegraviton}).}
\label{fig:routes}
\end{figure}

\paragraph{The dynamics of constituent exchange.}
For the argument above to apply, constituent exchange must account for the entire leading contribution to the higher partial waves of the inelastic amplitude. To establish this, in Section~\ref{sec:currents} we develop a general formalism for two-graviton scattering in BFSS at arbitrary ranks. The resulting expression for the transition matrix~(\ref{eq:transition}) includes all intermediate states of Matrix theory and is valid at arbitrary energies\footnote{We use Qi's construction of scattering states at finite rank~\cite{pieces} and extend his treatment of elastic $(2,1)$ scattering~\cite[App.~E.5.1]{tail}. In that process Qi showed that the second term in~(\ref{eq:transition}), describing propagation through intermediate states, is subleading for $\ell\geq4$. In inelastic scattering, with our choice of asymptotic wave functions, the direct term vanishes and the second term gives the entire amplitude.}. In Section~\ref{sec:estimates} we develop a systematic Born--Oppenheimer approximation to describe the scattering of extended gravitons at large separations.

\looseness=-1 For the partial waves $\ell\geq3$, constituent exchange is dominated by configurations in which the two daughter gravitons are separated by a distance comparable to the incident wavelength (Section~\ref{sec:scales}). Their relative motion must therefore be retained as an additional soft mode. In Section~\ref{sec:pairing} we develop a three-graviton effective description of the intermediate states in Fig.~\ref{fig:routes}(a,b), in which the two daughters and the other incoming graviton, which we call the spectator, propagate freely between splitting and fusion. In Section~\ref{sec:contact} we evaluate the overlap of the two bound-state tails and recover the familiar structure of light-cone perturbation theory for gravity, with two local three-graviton vertices connected by a single graviton propagator. We obtain this result without postulating a cubic interaction. Although the gravitons are extended bound states, their splitting and fusion are local on the scale of the collision.

In Section~\ref{sec:common} we examine the validity of this effective description. We argue that while further breakup costs arbitrarily little energy, each additional splitting probes another bound-state tail, thereby suppressing the contribution of such intermediate states. We also establish that the splitting amplitude is independent of the spectator, allowing us to interpret it as a universal three-graviton vertex.

\paragraph{The four-graviton amplitude and its properties.}
In Section~\ref{sec:amplitude} we combine constituent exchange with the long-range interaction to obtain the scalar amplitude $T_{FI}$ for both elastic and inelastic scattering,
\begin{equation}
 \boxed{\displaystyle T_{FI}=
 -\frac{8\pi^4 p^2(\mu_I\mu_F)^{7/4}}
 {\sqrt{\nu_I\nu_F}\,(1-Z^2)}+\cdots.}
 \label{eq:answer}
\end{equation}
Here $p^2$ is the squared magnitude of the mass-weighted relative transverse momentum and $Z$ is the cosine of the full scattering angle in ten spatial dimensions. The $\mu$'s are the reduced masses of the incoming and outgoing pairs, and the $\nu$'s are the corresponding identical-particle factors (Section~\ref{sec:spin}). The ellipsis denotes corrections that are subleading in $p$ for smooth wavepackets at fixed rank.

\enlargethispage{2\baselineskip}Equation~(\ref{eq:answer}) is our main result. With the polarization dependence fixed by supersymmetry, it gives the full amplitude at order $p^2$ for any allowed longitudinal momentum transfer. In Section~\ref{sec:amplitude} we explore the physical implications of this result.

It is remarkable that we recover the complete angular dependence of the gravitational amplitude. Even supersymmetry and factorization on the graviton poles would allow additional contributions at the same order in energy, which would signal a departure from locality. Despite the gapless continuum of multigraviton states, which could in principle give rise to such nonlocal contributions, we find that Matrix theory admits an effective description in terms of local gravitational interactions at leading order. Indeed, in Section~\ref{sec:gravity} we show that for each finite $N$, (\ref{eq:answer}) agrees with the tree amplitude of eleven-dimensional supergravity, including its absolute normalization\footnote{As Dine, Echols and Gray \cite{deg} emphasized, the DLCQ conjecture alone does not imply agreement with eleven-dimensional supergravity at low energies and finite $N$.}.

Using supersymmetry, we predict the $s$-channel contribution to the inelastic quadrupole from the higher partial waves. In Section~\ref{sec:singlegraviton} we calculate the quadrupole independently in Matrix theory from the bound-state tails. The continuum gives precisely the $t$- and $u$-channel exchanges, while the single rank-$N$ graviton in Fig.~\ref{fig:routes}(c) reproduces the predicted $s$-channel contribution with the correct normalization for every polarization. Thus gravitational crossing symmetry emerges in Matrix theory, even though the three exchange channels have very different microscopic descriptions.

Finally, in Section~\ref{sec:rotations} we take $N$ large. We recover the full spatial $SO(10)$ symmetry of the leading scattering amplitude, including rotations that mix the longitudinal and transverse directions, as well as their action on the graviton polarizations.

The appendices outline the calculations supporting these arguments. We give the detailed derivations, additional checks and code in a companion note and repository~\cite{companion}.

\paragraph{Relation to previous work.}
\looseness=-1 Parvizi and Fatollahi~\cite{pf} anticipated the description of longitudinal momentum transfer by the exchange of a bound state of D0-branes. Herderschee and Maldacena~\cite{hm} calculated the three-graviton amplitude at complex momenta and found agreement with eleven-dimensional supergravity at finite rank. Asano, Ishiki and Murayama~\cite{asano} reproduced its momentum dependence by localization.
The three-graviton coupling for the splitting $2\to(1,1)$ was subsequently reproduced numerically~\cite{msy,sz,bl}. Sanjurjo and Zikopoulos~\cite{sz} and Muramatsu~\cite{muramatsu} determined the normalization of the bound-state tail from the long-range interaction between two D0-branes, an idea we generalize to arbitrary rank\footnote{For related work on membrane scattering, compactified Matrix theory and matrix string theory see~\cite{pp,kk,ghv}, and on elastic scattering and protected amplitudes see~\cite{psw,pss,singleminus}.}.
At total rank three, Qi~\cite{tail} recovered the five-graviton tree amplitude for certain angular projections of graviton breakup and determined the leading elastic amplitude at finite angles, including constituent exchange.
Tropper and Wang~\cite{tw} derived eleven-dimensional Lorentz symmetry at large $N$ from the soft graviton theorems. Herderschee and Maldacena~\cite{softhm} derived these theorems in Matrix theory assuming a smooth large-$N$ limit.

\endgroup

\section{Kinematics of constituent exchange}\label{sec:spin}
\enlargethispage{2.1\baselineskip}
In this section we describe the kinematics of constituent exchange for arbitrary incoming and outgoing longitudinal momenta. We first show that supersymmetry fixes the polarization dependence of the scattering amplitude up to a single scalar function. We use this factorization to relate the trace and supertrace over polarizations. We then define the amplitudes for a graviton to split into two lower-rank gravitons, including the normalization for identical particles. Finally we determine the momenta and energy deficit of the three intermediate gravitons for each of the two exchanges. In Section~\ref{sec:ward} we use these results to calculate the angular dependence of the two traces and determine the splitting amplitudes. We summarize the results of both sections in Table~\ref{tab:summary}.

\looseness=-1 A two-graviton scattering channel (initial or final) consists of all states with a given pair of ranks. We use units in which $R_-=g_{\rm YM}^2=1$, where $g_{\rm YM}$ is the Yang--Mills coupling. The longitudinal momentum $p^+=a$ then plays the role of a nonrelativistic mass.
For two gravitons of ranks $a,b$, let $\mathbf R_1,\mathbf R_2$ denote their transverse center-of-mass positions, obtained by taking the normalized traces of the corresponding blocks of the nine transverse matrices. The mass-weighted relative coordinate (Jacobi coordinate) and the reduced mass are defined by
\[
 z=\sqrt{\mu_{ab}}\,(\mathbf R_1-\mathbf R_2),\qquad \mu_{ab}=\frac{ab}{a+b}.
\]
The relative momenta conjugate to $z$ are $\mathbf p=p\,\mathbf n$ and $\mathbf p'=p'\,\mathbf n'$, for the initial and final states, with $\mathbf n,\mathbf n'$ nine-dimensional unit vectors. We write $\mu_I=\mu_{ab}$ and $\mu_F=\mu_{a'b'}$. In the transverse center of mass the physical momenta are $\pm\sqrt{\mu_I}\,\mathbf p$ for the incoming pair and $\pm\sqrt{\mu_F}\,\mathbf p'$ for the outgoing pair, with the $+$ sign denoting  the first graviton. The light-cone energy is $E=p^2/2$ and the invariant energy squared is $s=2NE=Np^2$. We take the invariant center-of-mass energy $\sqrt{s}$ to zero in eleven-dimensional Planck units at fixed longitudinal momenta and angle. On shell $p'=p=\sqrt{2E}$ even for $\mu_I\ne\mu_F$.

The cosine of the transverse scattering angle is $x=\mathbf n\cdot\mathbf n'$. To relate it to the full scattering angle, we introduce the tenth spatial coordinate $x^{10}$ through $x^\pm=(x^0\pm x^{10})/\sqrt{2}$. In the center-of-mass frame the incoming and outgoing directions of the first graviton in each pair are
\[
 \Omega=(\sqrt{1-q^2}\,\mathbf n,q),\quad
 \Omega'=(\sqrt{1-(q')^2}\,\mathbf n',q'),\quad
 q=\frac{a-b}{N},\quad q'=\frac{a'-b'}{N}.
\]
Indeed a massless particle with longitudinal direction cosine $q$ carries a fraction $(1+q)/2=a/N$ of the total light-cone momentum. The cosine of the full scattering angle is therefore $Z=\Omega\cdot\Omega'=qq'+\sqrt{1-q^2}\sqrt{1-(q')^2}\,x$.

\looseness=-1
In light-cone gauge a graviton polarization is a symmetric traceless tensor in the nine transverse directions. In an orthonormal basis of 44 such tensors we label the incoming polarizations by $\lambda=(\lambda_1,\lambda_2)$ and the outgoing ones by $\lambda'=(\lambda'_1,\lambda'_2)$. As we show in the next subsection, supersymmetry fixes the polarization matrix $\mathbb T_{FI}(\mathbf p',\mathbf p)$ up to a scalar $T_{FI}(p,x)$, which by transverse rotational invariance depends on the directions only through $x$.

We denote the incoming and outgoing two-graviton wavepackets in relative momentum space by $\psi_{I,\lambda}(\mathbf p)$ and $\psi_{F,\lambda'}(\mathbf p')$, respectively. We normalize the incoming wavepacket by
\[
 \sum_\lambda\int\frac{\dd^9\mathbf p}{(2\pi)^9}\,|\psi_{I,\lambda}(\mathbf p)|^2=1,
\]
and similarly for the outgoing wavepacket. Before imposing $p'=p$, we relate the transition matrix $\mathbb T$ to the scattering matrix $S$ by
\[
 (S-\one)_{F\lambda',I\lambda}(\mathbf p',\mathbf p)
 =-2\pi\ii\delta(E'-E)\,[\mathbb T_{FI}(\mathbf p',\mathbf p)]_{\lambda'\lambda},
 \qquad E=p^2/2,\quad E'=(p')^2/2.
\]
To obtain the amplitude between wavepackets we integrate this kernel against $\psi_{F,\lambda'}^*(\mathbf p')\psi_{I,\lambda}(\mathbf p)$ with the same measure on each side and sum over $\lambda,\lambda'$. For unequal ranks we choose one ordering of the pair, for equal ranks we integrate over all $\mathbf p$ and impose Bose symmetry, $\psi_{I,(\lambda_1,\lambda_2)}(\mathbf p)=\psi_{I,(\lambda_2,\lambda_1)}(-\mathbf p)$.

We take the low-energy limit by lowering the characteristic momentum $p_0$ of the wavepackets while keeping their shape and normalization fixed. The integration over the outgoing momentum, together with energy conservation, supplies a factor of $p^7$. Thus the amplitude of order $p^2$ as in (\ref{eq:answer}) gives a connected scattering matrix element between normalized wavepackets of order $p_0^9$.

\subsection{Supersymmetry fixes the polarization dependence}\label{sec:pol}
\enlargethispage{\baselineskip}
In the basis of center-of-mass and relative fermions, supersymmetry fixes a universal polarization rotation $U(\mathbf n',\mathbf n)$ multiplying the scalar amplitude $T_{FI}(p,x)$. Bajaj and Lin \cite[Eqs.~(3.8)--(3.10)]{bl} derived this factorization for two D0-branes. Qi \cite[App.~E.4]{tail} used it in elastic $(2,1)$ scattering. The same factorization holds when the gravitons exchange longitudinal momentum, since the asymptotic supercharges governing their relative motion take the same form for every pair of ranks.

We include all 256 states of the supergraviton multiplet, with 44 polarizations of the graviton, 84 of the three-form and 128 of the gravitino. We denote the sixteen real fermionic coordinates of the two supergravitons by $\theta^{(1)}_\alpha$ and $\theta^{(2)}_\alpha$, respectively. For gravitons of ranks $a,b$ the center-of-mass and relative fermionic coordinates are
\[
 \theta^{\rm cm}_\alpha=
 \frac{\sqrt a\,\theta^{(1)}_\alpha+\sqrt b\,\theta^{(2)}_\alpha}{\sqrt{a+b}},
 \qquad
 \eta_\alpha=
 \frac{\sqrt b\,\theta^{(1)}_\alpha-\sqrt a\,\theta^{(2)}_\alpha}{\sqrt{a+b}}.
\]
For the outgoing pair we replace $(a,b)$ by $(a',b')$. The sixteen relative fermions satisfy $\{\eta_\alpha,\eta_\beta\}=\delta_{\alpha\beta}$.

Recall that in light-cone quantization the 32 supercharges fall into two sets of sixteen \cite[Eq.~(2.4)]{bfss}. The anticommutators of the kinematical supercharges give the longitudinal momentum $P^+$. At fixed $P^+$ these charges are proportional to the center-of-mass fermions $\theta^{\rm cm}_\alpha$. Their conservation therefore implies that $\mathbb T_{FI}$ acts as the identity on the center-of-mass states. We denote its action on the relative states by $\widetilde{\mathbb T}_{FI}$.

The anticommutators of the dynamical supercharges give the light-cone Hamiltonian $P^-=H$, so these charges depend on the interactions. To constrain the scattering amplitude we need only their action on the asymptotic states, where the two gravitons propagate freely. Take real symmetric matrices satisfying $\{\gamma_i,\gamma_j\}=2\delta_{ij}\one$, $i,j=1,\ldots,9$. For a graviton of rank $a$ and transverse momentum $\mathbf k$, the sixteen free dynamical supercharges are $q_\alpha^{(1)}=k_i(\gamma_i)_{\alpha\beta}\theta_\beta^{(1)}/\sqrt a$. For two gravitons the supercharges add. In the transverse center-of-mass frame their momenta are $\pm\sqrt{\mu_{ab}}\,\mathbf p$, so the fermions enter only through the combination $\sqrt{\mu_{ab}}(\theta^{(1)}/\sqrt a-\theta^{(2)}/\sqrt b)=\eta$. The relative supercharges therefore take the rank-independent form $q_\alpha(\mathbf p)=p_i(\gamma_i)_{\alpha\beta}\eta_\beta$. A real unit spinor $v$ selects a normalized linear combination of these charges,
\begin{equation}
 q_v(\mathbf p)=v_\alpha q_\alpha(\mathbf p)=(\gamma(\mathbf p)v)\cdot\eta,\qquad
 \gamma(\mathbf p)=p_i\gamma_i,\qquad q_v(\mathbf p)^2=p^2/2 .
\end{equation}

At fixed $E>0$ conservation of the supercharges gives $q_v(\mathbf p')\widetilde{\mathbb T}_{FI}=\widetilde{\mathbb T}_{FI}q_v(\mathbf p)$ for every $v$. The incoming and outgoing supercharges differ only by the direction of the relative momentum. We therefore seek a rotation of the relative fermions that maps one set of supercharges into the other. To solve this Ward identity, note that the sixteen-dimensional rotation $\mathcal R=\gamma(\mathbf n')\gamma(\mathbf n)$ takes $\gamma(\mathbf n)v$ to $\gamma(\mathbf n')v$. We need the unitary operator $U(\mathbf n',\mathbf n)$ that implements this rotation on the 256 relative polarization states. This operator is the spin lift of $\mathcal R$ to $\spin(16)$, characterized by
\[
 U(w\cdot\eta)U^{-1}=(\mathcal R w)\cdot\eta
 \qquad\text{for every }w\in\mathbb R^{16}.
\]
The two possible lifts differ by a sign. We choose $U$ by continuity from $U(\mathbf n,\mathbf n)=\one$. Taking $w=\gamma(\mathbf p)v$ and using $p'=p$ then gives $Uq_v(\mathbf p)U^{-1}=q_v(\mathbf p')$.

Removing this rotation from the scattering amplitude, we find that $U^{-1}\widetilde{\mathbb T}_{FI}$ commutes with every $q_v(\mathbf p)$. Since $\gamma(\mathbf n)^2=\one$, these charges span all sixteen relative fermions, which act irreducibly on the 256 relative states. Schur's lemma then gives
\begin{equation}
 \boxed{\widetilde{\mathbb T}_{FI}(\mathbf p',\mathbf p)=U(\mathbf n',\mathbf n)\,T_{FI}(p,x).}
 \label{eq:polarizationfactor}
\end{equation}
Thus supersymmetry fixes the form of the scattering amplitude up to a single scalar function $T_{FI}(p,x)$.

\subsection{The trace and supertrace over polarizations}\label{sec:polsums}
The trace and the supertrace over polarizations give us two ways of measuring the same scalar amplitude $T_{FI}(p,x)$. The spin-independent long-range interaction contributes to only one of them, whereas constituent exchange contributes to both. By comparing the two measurements we can thus determine the strength of constituent exchange (Section~\ref{sec:ward}).

The 128 bosonic and 128 fermionic states of the relative multiplet form the two chiral components of a $\spin(16)$ spinor. The ordinary trace $\ord$ and the supertrace $\partr$ are the sum and difference of the two chiral traces. Suppressing rank labels and normalizing by the total number of states, we write
\[
 \ord=\frac{1}{256}\tr\widetilde{\mathbb T},\qquad
 \partr=\frac{1}{256}\tr\!\left[(-1)^{F_{\rm rel}}\widetilde{\mathbb T}\right],
\]
where $F_{\rm rel}$ is the relative fermion number and $(-1)^{F_{\rm rel}}$ is the chirality operator.

The angular factors are the normalized character and supercharacter of $U$. Each of the eight eigenvalue pairs $\exp(\pm\ii\arccos x)$ of $\mathcal R$ contributes $\cos(\tfrac12\arccos x)$ to the normalized character. Reversing $\mathbf n'$ multiplies $U$ by a $2\pi$ rotation in $\spin(9)$, which acts as fermion parity. The supercharacter at $x$ is therefore the character at $-x$, giving
\begin{equation}
 \ord=W(x)T,\qquad \partr=W(-x)T,\qquad W(x)=\frac{(1+x)^4}{16}.
 \label{eq:characters}
\end{equation}
Fermion parity is proportional to $\eta_1\cdots\eta_{16}$. Since ordered products of distinct fermions are orthogonal under the trace, the supertrace isolates the term containing all sixteen relative fermions. In elastic scattering of a D0-brane from a rank-$A$ graviton (Fig.~\ref{fig:elastic}), the spin-independent interaction thus drops out of the supertrace.

\subsection{Graviton splitting amplitude}\label{sec:splitting}
For real on-shell momenta, conservation of energy forbids a graviton from decaying into two gravitons with nonzero relative momentum. Nevertheless, in Matrix theory the wave function of a single graviton contains configurations in which it has split into two widely separated gravitons. Following the analysis of two D0-branes \cite{sz}, we use the asymptotic form of this wave function to define a splitting amplitude.

Consider the normalized internal wave function of the unique rank-$(a+b)$ threshold bound state~\cite{zero} in the region where $a$ D0-branes are far from the remaining ones.
In a gauge adapted to the two groups the nine transverse matrices take the form
\[
 X_i=\begin{pmatrix}X_i^{(1)}&W_i\\ W_i^\dagger&X_i^{(2)}\end{pmatrix},
 \qquad i=1,\ldots,9,
\]
where the diagonal blocks have ranks $a$ and $b$, and the off-diagonal matrices $W_i$ describe strings stretched between the two groups. At large separations these strings behave as harmonic oscillators whose frequencies grow linearly with the separation. Using the results of~\cite{zero} on the asymptotic behavior of well-separated clusters, we derive the factorization of the bound-state wave function proposed by Lin and Yin~\cite{ly} (Section~S1.4 of~\cite{companion}). At leading order the tail factorizes into the normalized internal states of the daughters, the normalized oscillator ground state and a relative wave function of the mass-weighted separation $z$ of their centers\footnote{Separating the gauge rotations that mix the two blocks from the physical coordinates introduces a Jacobian $\mathcal J$ in the matrix measure. We absorb $\sqrt{\mathcal J}$ into the wave function, so that after projecting onto the normalized internal and oscillator states we use the flat measure $\dd^9z$ for the relative motion \cite[App.~A]{pieces}.}.

Rotational invariance fixes the angular dependence of the relative wave function. The center-of-mass fermions carry the polarization of the parent graviton, leaving its internal state a rotational singlet. Yet the 256 relative polarization states transform as $44\oplus84\oplus128$ under $\spin(9)$ and contain no singlet. The orbital harmonics in nine dimensions are symmetric traceless tensors, so only the $44$ can combine with the orbital motion to form a singlet. Its two indices require an $\ell=2$ harmonic, a quadrupole~\cite{ly}. For a unit vector $u$ along the separation the corresponding angular wave is
\[
 Y(u)=\left(u_i u_j-\frac{\delta_{ij}}9\right)|ij\rangle,\qquad
 \langle Y(v),Y(u)\rangle=(v\cdot u)^2-\frac19,
\]
where $|ij\rangle$ are the relative polarization states in the symmetric traceless tensor representation of $\spin(9)$, and the second relation fixes their normalization for unit vectors $u,v$.

The parent lies at the threshold for splitting into the two daughters. At large separation their relative wave function therefore obeys the free Schr\"odinger equation at zero energy to leading order. In nine dimensions the decaying quadrupole solution falls as $|z|^{-9}$. We denote by $A_{ab}$ the complex coefficient of this tail in the normalized wave function of the rank-$(a+b)$ parent graviton. As in the $2\to(1,1)$ case \cite{msy,sz}, we define the splitting amplitude $g_{ab}$ by Fourier transforming the tail in the conventions of Qi \cite[Eqs.~(2.1)--(2.2)]{tail},
\begin{equation}
 A_{ab}|z|^{-9}Y(\widehat z)
 \quad\longleftrightarrow\quad -2g_{ab} Y(\widehat{\mathbf p}),
 \qquad g_{ab}=\frac{\Omega_8}{18}A_{ab},\qquad
 \Omega_8=|\sph^8|=\frac{32\pi^4}{105}.
 \label{eq:tail}
\end{equation}
Here hats denote unit vectors and $\Omega_8$ is the area of the unit eight-sphere\footnote{To transform the leading tail we extend it through $z=0$ by writing $|z|^{-9}Y(\widehat z)=|ij\rangle\partial_i\partial_j|z|^{-7}/63$ as a distribution. The Fourier coefficient in (\ref{eq:tail}) then follows from $-\nabla^2|z|^{-7}=7\Omega_8\,\delta(z)$.}. With this normalization the three-graviton splitting vertex takes the form $g_{ab}p_i p_j|ij\rangle$, as we explain in Section~\ref{sec:contact}. The coupling $g_{ab}$ is independent of polarization.

\paragraph{Counting identical particles.}
We encounter identical particles in two places, in the initial or final scattering states and among the two gravitons participating in a splitting or fusion. Since our polarization traces include the entire supergraviton multiplet, we must account for both Bose and Fermi statistics. We therefore impose graded exchange symmetry. Exchanging the momenta and polarizations gives a minus sign only when both particles are fermions. For two identical outgoing gravitons, exchange leaves the center-of-mass fermion creation operators unchanged and reverses the sign of each relative one. Thus the outgoing wavepacket satisfies
\[
 (\mathsf X\psi_F)(\mathbf p')=(-1)^{F_{\rm rel}}\psi_F(-\mathbf p')=\psi_F(\mathbf p'),
\]
where $\psi_F$ is the outgoing wavepacket in this basis and $\mathsf X$ implements graded exchange. Reversing $\mathbf n'$ multiplies $U$ by the same parity, the central element of $\spin(9)$. Consequently $T_{FI}$ is even in $x$ when the outgoing ranks coincide.

For $a=b$ the normalized two-graviton state in Fock space carries a factor $1/\sqrt{2!}$. The two ways of assigning the gravitons to labeled external legs then give a net factor of $\sqrt2$. We therefore distinguish the coefficient of the normalized wave from the coupling to two labeled particles,
\begin{equation}
 \widehat g_{ab}=\sqrt{1+\delta_{ab}}\,g_{ab}.
 \label{eq:labels}
\end{equation}
For each exchange process we therefore use the product of the two labeled couplings, divided by $\sqrt{\nu_I\nu_F}$ to account for the normalization of the external states, where $\nu_I=1+\delta_{ab}$ and $\nu_F=1+\delta_{a'b'}$. When the outgoing gravitons are identical we include both assignments of their momenta.

\enlargethispage{2\baselineskip}
\subsection{The \texorpdfstring{$t$- and $u$-channel}{t- and u-channel} exchanges}\label{sec:exchange}
The two exchanges in Fig.~\ref{fig:routes}(a,b) connect the same initial and final states through different intermediate states. We now determine how much longitudinal momentum each exchange transfers and how the energy of the intermediate state depends on the scattering angle. In Section~\ref{sec:exchangeangles} we use these results to calculate the contribution of each exchange to the trace and supertrace of Section~\ref{sec:polsums}. Supersymmetry then fixes the relative weight of the two exchanges (Section~\ref{sec:recursion}).

For a change of partition we order the ranks, reversing the process if necessary, so that
\begin{equation}
 I=(a,b)\longrightarrow F=(a',b'),\qquad a>a'\ge b'>b.
 \label{eq:routes}
\end{equation}
The rank-$a$ graviton transfers $k_1=a-a'=b'-b$ units to the rank-$b$ graviton in the $t$ channel (Fig.~\ref{fig:routes}(a)) and $k_2=a-b'=a'-b$ in the $u$ channel (Fig.~\ref{fig:routes}(b)). The corresponding products of splitting amplitudes are
\begin{equation}
 U_1=\widehat g_{a',k_1}\widehat g_{k_1,b}^*,\qquad
 U_2=\widehat g_{b',k_2}\widehat g_{k_2,b}^* .
 \label{eq:products}
\end{equation}
In each product the first factor describes the splitting of the rank-$a$ graviton and the second the fusion of the transferred graviton with the rank-$b$ graviton. Since the Hamiltonian is Hermitian, the coupling for fusion is the complex conjugate of the coupling for the reverse splitting. At each vertex we call the graviton that passes through unchanged the spectator. At the splitting it is the incoming graviton of rank $b$. At the fusion it is the outgoing graviton of rank $a'$ in the $t$ channel or $b'$ in the $u$ channel.

The two vertices select different pairs of the three intermediate gravitons. Denote their mass-weighted relative momenta by $\boldsymbol{\xi}_i$ for the two split daughters and $\boldsymbol{\xi}_f$ for the pair that fuses. In either grouping the light-cone energy $E_3$ of the three free gravitons is given by
\[
 2E_3=|\mathbf p|^2+|\boldsymbol{\xi}_i|^2
     =|\mathbf p'|^2+|\boldsymbol{\xi}_f|^2 .
\]
The change of spectator is therefore an orthogonal rotation. We choose the orientations of the internal momenta so that each transverse component transforms by the same rotation,
\[
 \begin{pmatrix}\mathbf p'\\ \boldsymbol{\xi}_f\end{pmatrix}
 =
 \begin{pmatrix}r&d\\-d&r\end{pmatrix}
 \begin{pmatrix}\mathbf p\\ \boldsymbol{\xi}_i\end{pmatrix},
 \qquad d=\sqrt{1-r^2}.
\]

The spectator at fusion is the first outgoing graviton in the $t$ channel and the second in the $u$ channel. As one of the two daughters, it inherits a fraction of the parent momentum proportional to its rank. Adding its momentum in the transverse center of mass of the daughters gives
\[
 \begin{aligned}
  +\sqrt{\mu_F}\,\mathbf p'&=\frac{a'}{a}\sqrt{\mu_I}\,\mathbf p+
          \sqrt{\mu_{a' k_1}}\,\boldsymbol{\xi}_i && (t),\\
  -\sqrt{\mu_F}\,\mathbf p'&=\frac{b'}{a}\sqrt{\mu_I}\,\mathbf p-
          \sqrt{\mu_{b' k_2}}\,\boldsymbol{\xi}_i && (u).
 \end{aligned}
\]
Reading off the coefficient of $\mathbf p$ in $\mathbf p'$ gives the two rotation cosines
\begin{equation}
 r_1=\sqrt{\frac{a'b}{D_1}},\quad r_2=-\sqrt{\frac{b'b}{D_2}},
 \quad D_1=ab',\quad D_2=aa' .
 \label{eq:r}
\end{equation}
Thus the rotation depends only on the ranks. For either channel $\alpha=1,2$ we write $r=r_\alpha$ and $d=d_\alpha$. At fixed $\mathbf p$ the rotation gives the Jacobian $\dd^9\boldsymbol{\xi}_i=d^{-9}\dd^9\mathbf p'$. On shell we find
\[
 \boldsymbol{\xi}_i=\frac{p}{d}(\mathbf n'-r\mathbf n),\qquad
 \boldsymbol{\xi}_f=\frac{p}{d}(r\mathbf n'-\mathbf n).
\]
The scattering angle enters through
\begin{equation}
 \begin{aligned}
 |\boldsymbol{\xi}_i|^2=|\boldsymbol{\xi}_f|^2&=\frac{p^2}{d^2}h,
 &\qquad h&=1+r^2-2rx,\\
 \boldsymbol{\xi}_i\cdot\boldsymbol{\xi}_f&=-\frac{p^2}{d^2}b_r,
 & b_r&=(1+r^2)x-2r.
 \end{aligned}
 \label{eq:internalmom}
\end{equation}
We write $h_\alpha$ for $h$ evaluated at $r_\alpha$. Since the binding energy is zero, $E_3$ exceeds the incident energy $E=p^2/2$ by the relative kinetic energy of the daughters. The energy deficit is therefore
\[
 \Delta E=E-E_3=-\frac{|\boldsymbol{\xi}_i|^2}{2}
              =-\frac{|\boldsymbol{\xi}_f|^2}{2}=-\frac{p^2h}{2d^2}.
\]

The same kinematics applies to constituent exchange in elastic scattering of a D0-brane from a rank-$A$ graviton. In this case only the $u$-channel exchange transfers longitudinal momentum, with $r=-1/A$.

\begingroup\linespread{1.03}\selectfont
\section{Graviton splitting and the universality of the gravitational coupling}\label{sec:ward}
We now use supersymmetry to determine the splitting amplitudes defined in Section~\ref{sec:splitting}. We first calculate the angular dependence of constituent exchange (Section~\ref{sec:exchangeangles}). We then use elastic scattering to determine the amplitude for emission of a single D0-brane (Section~\ref{sec:elastic}), and inelastic scattering to determine all the splitting amplitudes, including their relative phases (Section~\ref{sec:recursion}). The results of Sections~\ref{sec:spin} and~\ref{sec:ward} are summarized in Table~\ref{tab:summary}.

\subsection{The angular dependence of constituent exchange}\label{sec:exchangeangles}
Eliminating the common scalar amplitude from the two polarization traces in (\ref{eq:characters}), we obtain the Ward identity
\begin{equation}
 W(-x)\ord=W(x)\partr .
 \label{eq:ward}
\end{equation}

We now calculate the contribution of each exchange in Fig.~\ref{fig:routes}(a,b) to the two polarization traces in (\ref{eq:ward}). The change of spectator mixes the external and internal fermions by the same rotation as the momenta in Section~\ref{sec:exchange}. Combining the sixteen real fermions of each relative motion into eight complex modes, we can consider one pair of external and internal modes at a time. The vacuum and the doubly occupied state are invariant, while each singly occupied state has diagonal matrix element $r$.

In the basis of internal occupation numbers $n_{\rm int}=0,1$, the trace and supertrace over the external mode give, respectively,
\[
 \begin{pmatrix}1+r&0\\0&r+1\end{pmatrix}=(1+r)\one,\qquad
 \begin{pmatrix}1-r&0\\0&r-1\end{pmatrix}=(1-r)(-1)^{n_{\rm int}} .
\]
Since the quadrupole $Y$ in (\ref{eq:tail}) is bosonic, the eight modes give $(1+r)^8$ in the trace and $(1-r)^8$ in the supertrace. In both cases we are left with the overlap of the two quadrupoles\footnote{The quadrupole refers to the relative motion of the daughters, whereas the restriction $\ell\geq3$ applies to the relative motion of the two scattering gravitons.}. By (\ref{eq:internalmom}), the cosine of the angle between the two internal momenta is $-b_r/h$, giving an overlap of $b_r^2/h^2-1/9$.

We now calculate the leading exchange contribution to either trace for $\ell\geq3$. Each momentum-space tail contains a factor of $1/\Delta E$. Multiplying their overlap by the energy deficit $\Delta E$ thus leaves a single energy denominator, as expected in second-order perturbation theory. We justify this prescription and the restriction to constituent exchange in inelastic scattering for $\ell\geq3$ in Sections~\ref{sec:physical} and~\ref{sec:propagator}. Using $\Delta E=-p^2h/(2d^2)$ and the Jacobian $d^{-9}$ given just below (\ref{eq:r}), we factor out $p^2$ and the splitting amplitudes. We denote the remaining angular dependence of a single exchange by $X_r^+(x)$ for the ordinary trace and $X_r^-(x)$ for the supertrace. We find
\begin{equation}
 X_r^\pm(x)=-\frac{2}{d^{11}}\,
 \frac{(1\pm r)^8}{256}\,\frac{b_r^2-h^2/9}{h}.
 \label{eq:X}
\end{equation}
The functions $X_r^\pm(x)$ are universal, depending on the ranks only through the rotation parameter $r$ in (\ref{eq:r}). Reversing the outgoing direction and interchanging the two outgoing gravitons takes $x\to-x$ and $r\to-r$, interchanging the trace and supertrace. Thus~\mbox{$X_r^-(-x)=X_{-r}^+(x)$}.

In inelastic scattering, we add the contributions of the $t$- and $u$-channel exchanges. Including the identical-particle factors of Section~\ref{sec:splitting}, we obtain
\[
 \frac{p^2}{\sqrt{\nu_I\nu_F}}
 \left[U_1 X_{r_1}^{\pm}(x)+U_2 X_{r_2}^{\pm}(x)\right].
\]
Here $U_1$ and $U_2$ are the $t$- and $u$-channel products of splitting and fusion amplitudes in (\ref{eq:products}). This expression gives the complete leading contribution to both traces for $\ell\ge3$. Dividing by the angular factors $W(\pm x)$ would mix the unknown lower partial waves into the higher ones.

Only $U_1$ and $U_2$ remain unknown. For either exchange separately, the ratio $X_r^+/X_r^-$ is independent of the scattering angle, whereas the supersymmetry Ward identity~(\ref{eq:ward}) requires the ratio of the two traces to be $(1+x)^4/(1-x)^4$. As we show in Section~\ref{sec:recursion}, even allowing for arbitrary contributions to the first three partial waves, this requirement fixes the relative weight of the two exchanges. In the next subsection we first apply this identity to elastic scattering, where the strength of the direct interaction is known.

\subsection{Elastic scattering fixes the splitting strength}\label{sec:elastic}
Consider elastic $(A,1)$ scattering with $A\ge2$. To see how supersymmetry relates the splitting strength to the long-range interaction, we compare the contributions of the two processes in Fig.~\ref{fig:elastic} to the trace and supertrace (Table~\ref{tab:inputs}). In Fig.~\ref{fig:elastic}(a) the rank-$A$ graviton remains intact, and we take as input the familiar long-range interaction $-15A v^4/(16|\mathbf R_1-\mathbf R_2|^7)$~\cite{bfss}. Its Fourier transform gives the first row of the table, where $y=(1-x)/2$. Being spin independent, this interaction contributes only to the ordinary trace. The spin-dependent terms in its supersymmetric completion contain antisymmetrized products of two to eight relative fermions~\cite{psw,pss} and hence contribute to neither trace, by the argument at the end of Section~\ref{sec:polsums}.

The D0-brane can also replace a constituent of the graviton (Fig.~\ref{fig:elastic}(b)). The two vertices of this $u$-channel exchange describe the splitting $A\to(A-1,1)$ and its reverse. The product of couplings in (\ref{eq:products}) therefore reduces to $U_2=|\widehat g_{A-1,1}|^2$, independent of the phase of the splitting amplitude. We use $G_A$ as shorthand for this squared magnitude. For the second row we use (\ref{eq:X}) with $r=-1/A$ from (\ref{eq:r}). The table gives the angular dependence of the trace and supertrace before we project them onto partial waves.

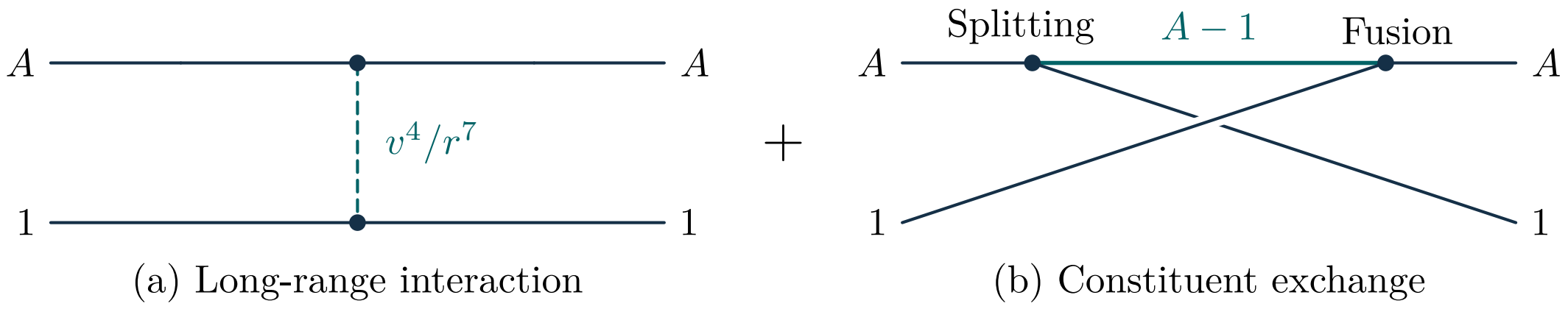
\begin{figure}[htbp]
\centering
\begin{tikzpicture}[x=.95cm,y=.87cm,font=\small,
    leg/.style={draw=ink,line width=.78pt,line cap=round,line join=round},
    vertex/.style={circle,fill=ink,inner sep=1.5pt}]
\foreach \shiftx in {0,8.05}{
  \begin{scope}[shift={(\shiftx,0)}]
    \draw[leg] (0,.75) node[left] {$A$} -- (1.23,.75);
    \draw[leg] (4.57,.75) -- (5.8,.75) node[right] {$A$};
    \node[left] at (0,-.9) {$1$};
    \node[right] at (5.8,-.9) {$1$};
  \end{scope}
}
\draw[leg] (1.23,.75)--(4.57,.75);
\draw[leg] (0,-.9)--(5.8,-.9);
\draw[leg,draw=teal,densely dashed] (2.9,.75)--(2.9,-.9)
 node[midway,right=3pt,text=teal] {$v^4/r^7$};
\node[vertex] at (2.9,.75) {};
\node[vertex] at (2.9,-.9) {};
\node at (2.9,-1.52) {(a) Long-range interaction};
\node at (6.925,-.075) {\Large $+$};
\begin{scope}[shift={(8.05,0)}]
  \draw[leg,draw=teal,line width=1.05pt] (1.23,.75)--(4.57,.75)
   node[midway,above=1pt,text=teal] {$A-1$};
  \draw[leg] (1.23,.75)--(5.8,-.9);
  \draw[leg] (0,-.9)--(4.57,.75);
  \begin{scope}
    \clip (2.6,-.3) rectangle (3.2,.5);
    \draw[leg,preaction={draw=white,line width=4pt}] (0,-.9)--(4.57,.75);
  \end{scope}
  \node[vertex] at (1.23,.75) {};
  \node[vertex] at (4.57,.75) {};
  \node[above=1pt] at (1.12,.75) {Splitting};
  \node[above=1pt] at (4.68,.75) {Fusion};
  \node at (2.9,-1.52) {(b) Constituent exchange};
\end{scope}
\end{tikzpicture}
\caption{Elastic scattering of a D0-brane from a rank-$A$ graviton. Light-cone time runs from left to right. In (a) the graviton remains intact. In (b) it emits one D0-brane and absorbs the incident one. Supersymmetry constrains the sum of (a) and (b). Since the amplitudes for splitting and fusion are complex conjugates, the known strength of the long-range interaction in (a) determines the magnitude of the splitting amplitude in (b).}
\label{fig:elastic}
\end{figure}

\begin{table}[!htb]
\centering
\vspace{.35\baselineskip}
\renewcommand{\arraystretch}{1.45}
\begin{tabular*}{.96\linewidth}{@{\extracolsep{\fill}}l@{\quad}lcc@{}}
\toprule
\multicolumn{2}{@{}l}{Process} & Trace $\ord/p^2$ & Supertrace $\partr/p^2$\\
\midrule
\addlinespace[2pt]
Fig.~\ref{fig:elastic}(a) & direct interaction & $\displaystyle C_{A1}\frac{(1-y)^2}{4y}$ & $0$\\[4pt]
Fig.~\ref{fig:elastic}(b) & constituent exchange & $G_A X_r^+$ & $G_A X_r^-$\\
\bottomrule
\end{tabular*}
\caption{Contributions to elastic $(A,1)$ scattering at order $p^2$. Here $C_{A1}=-2\pi^4 A\mu_{A1}^{3/2}$ is the coefficient of the long-range interaction in momentum space.}
\label{tab:inputs}
\vspace{.35\baselineskip}
\end{table}

\begin{samepage}
The partial waves with $\ell\ge3$ suffice to determine $G_A$. As we show presently, supersymmetry relates the residue of the forward pole in the ordinary trace to the cubic term in the supertrace. The unknown partial waves with $\ell=0,1,2$ can affect neither, since they contribute at most quadratic polynomials in $y$ to each trace.
\par\end{samepage}

We can distinguish possible additional direct interactions from the $v^4/r^7$ interaction by their energy dependence. At fixed transverse momentum transfer $Q^2=|\mathbf p'-\mathbf p|^2=4p^2y$, the first row of Table~\ref{tab:inputs} gives a contribution to the ordinary trace proportional to
\[
 p^2\frac{(1-y)^2}{4y}=\frac{p^4}{Q^2}-\frac{p^2}{2}+\frac{Q^2}{16}.
\]
The first term is quadratic in the incident energy, whereas the additional contributions are at most linear (\hyperref[deriv:forcepower]{Appendix~\ref*{app:osc}}). We can therefore eliminate them by combining scattering experiments at different energies. In Section~S3.4 of~\cite{companion} we construct a combination of wavepackets that implements this subtraction using only partial waves with $\ell\geq3$, without assuming analyticity of the unknown interactions.

We show in Sections~S3.4 and S3.5 of~\cite{companion} that after this subtraction the two processes in Table~\ref{tab:inputs} account for the entire contribution of order $p^2$ to both traces at each fixed $\ell\ge3$.

The cubic term in the supertrace comes entirely from constituent exchange. To exhibit it, we rewrite (\ref{eq:X}) as
\begin{equation}
 X_r^\pm(x)=-\frac{r^2 W(\pm x)}{2d^3 h}
       +\frac{r}{8d^3}y^3+R_2^\pm(y),
 \label{eq:cubic}
\end{equation}
where $R_2^\pm$ are polynomials of degree at most two. For an exchange carrying nonzero longitudinal momentum at fixed ranks, (\ref{eq:r}) gives $|r|<1$. Thus $h=(1-r)^2+4ry$ is nonzero at $y=0$ and both exchange kernels are regular in the forward direction. Since $W(-x)=y^4$, the pole term in $X_r^-$ starts at order $y^4$.

With $W(x)=(1-y)^4$, the Ward identity (\ref{eq:ward}) reads $\frac{y^4}{(1-y)^4}\,\frac{\ord}{p^2}=\frac{\partr}{p^2}$. Equating the cubic terms in the expansion about the forward direction $y=0$, we obtain
\begin{equation}
 \underbrace{\vphantom{\frac{rG_A}{8d^3}}\frac{C_{A1}}4}_{\text{Fig.~\ref{fig:elastic}(a)}}=
 \underbrace{\frac{rG_A}{8d^3}}_{\text{Fig.~\ref{fig:elastic}(b)}} .
 \label{eq:cubicmatch}
\end{equation}
On the left the factor of $y^4$ singles out the forward pole of the long-range interaction. Substituting $r=-1/A$ and $d=\sqrt{1-r^2}$, we find
\begin{equation}
 G_A=\frac{2d^3}{r}\,C_{A1}=4\pi^4\sqrt A\,(A-1)^{3/2}.
 \label{eq:elastic}
\end{equation}
The $\ell=3$ partial wave is the first for which the centrifugal barrier suppresses short-distance contributions at order $p^2$. Had we left it undetermined, the supertrace would contain an unknown cubic term in $y$ and (\ref{eq:cubicmatch}) would no longer fix $G_A$.

\subsection{The relative weight of the \texorpdfstring{$t$- and $u$-channel}{t- and u-channel} exchanges}\label{sec:recursion}
The long-range $v^4/r^7$ interaction preserves the ranks of the two gravitons and therefore does not contribute to inelastic scattering. We can nevertheless apply the same Ward identity as in Section~\ref{sec:elastic}, now to determine the relative weight of the two exchanges. As discussed in Section~\ref{sec:exchangeangles}, only the $t$- and $u$-channel exchanges contribute at leading order to the partial waves with $\ell\geq3$. Both are regular at $y=0$, so $y^4\ord/(1-y)^4$ has no cubic term. Supersymmetry therefore requires the two cubic terms in the supertrace to cancel. Using (\ref{eq:cubic}) for each exchange, we find
\begin{equation}
 \frac{r_1 U_1}{d_1^3}+\frac{r_2 U_2}{d_2^3}=0 .
 \label{eq:interference}
\end{equation}

Substituting the rotation cosines (\ref{eq:r}), we obtain for nonzero coupling products
\begin{equation}
 \frac{U_2}{U_1}=\sqrt{\frac{b'}{a'}}\left(\frac{a-b'}{a-a'}\right)^{3/2}>0 .
 \label{eq:relativeweight}
\end{equation}
Supersymmetry thus fixes the relative phase of the two coupling products. Under a rephasing of the one-graviton states, the two coupling products acquire the same overall phase, so their ratio is independent of this choice.

Scattering a single D0-brane from a rank-$A$ graviton allows us to relate two splittings that differ by transferring one unit of longitudinal momentum from one daughter to the other (Fig.~\ref{fig:six}). Elastic scattering fixes $|\widehat g_{A-1,1}|$ and, since the incident D0-brane participates in every fusion, the magnitudes of all the fusion amplitudes we need.
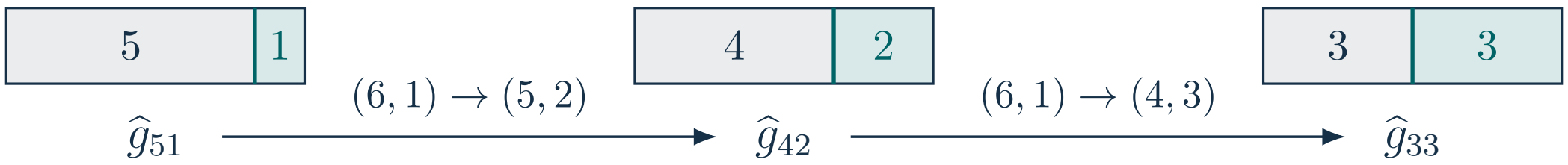
\begin{figure}[!htb]
\centering
\begin{tikzpicture}[x=1cm,y=1cm,>=Latex,text=ink]
  \foreach \x/\a/\b in {0/5/1,5.56/4/2,11.12/3/3}{
    \begin{scope}[shift={(\x,0)}]
      \fill[ink!9] (-1.32,0.1) rectangle ({-1.32+.44*\a},.77);
      \fill[teal!15] ({-1.32+.44*\a},.1) rectangle (1.32,.77);
      \draw[ink,line width=.6pt] (-1.32,.1) rectangle (1.32,.77);
      \draw[teal,line width=1pt] ({-1.32+.44*\a},.1) -- ++(0,.67);
      \node at ({-1.32+.22*\a},.435) {$\a$};
      \node[teal] at ({1.32-.22*\b},.435) {$\b$};
      \node at (0,-.37) {\large$\widehat g_{\a\b}$};
    \end{scope}
  }
  \foreach \x/\a/\b in {0/5/2,5.56/4/3}{
    \draw[->,ink,line width=.65pt] ({\x+.59},-.37) -- ({\x+4.97},-.37)
    node[midway,above=1pt,font=\small] {$(6,1)\to(\a,\b)$};
  }
\end{tikzpicture}
\caption{Splittings for the example of a rank-six graviton. The lengths of the two segments give the longitudinal momenta of the daughters in D0-brane units. Elastic $(6,1)$ scattering fixes $|\widehat g_{51}|$. Each arrow labels a separate scattering experiment in which the splittings to its left and right enter the $t$ and $u$ channels, respectively. Their interference determines the next coupling.}
\label{fig:six}
\end{figure}

In order to apply the argument recursively, we factor out a symmetric function of the daughter ranks which reduces to $\sqrt{G_A}$ for $(a,b)=(A-1,1)$. Define
\begin{equation}
 \kappa_{ab}=\frac{\widehat g_{ab}}{2\pi^2 (a+b)^{1/4}(ab)^{3/4}} .
\end{equation}
Equation~(\ref{eq:elastic}) allows us to choose the phase of each successive bound state so that $\kappa_{A-1,1}=1$. Take $I=(A,1)$ and $F=(A-k,k+1)$ in (\ref{eq:routes}), so that $k_1=k$ and $k_2=A-k-1$. Substituting (\ref{eq:r}) into (\ref{eq:interference}) gives
\begin{equation}
 \kappa_{A-k,k}\kappa_{k,1}^*
 =\kappa_{A-k-1,k+1}\kappa_{A-k-1,1}^*,\qquad
 1\le k<\lfloor A/2\rfloor .
 \label{eq:adjacent}
\end{equation}
Both factors with a unit daughter are now one. Thus the comparison determines the complex splitting amplitude for $(A-k-1,k+1)$ from that for $(A-k,k)$. Starting with $k=1$, we reach every partition. This gives\footnote{While this work was in progress, Ying~\cite[Eq.~(B.42)]{ying} obtained the same value of $|\widehat g_{ab}|$ for arbitrary ranks by expressing the three-graviton amplitude of Herderschee and Maldacena~\cite{hm} in the normalization used here.}
\begin{equation}
 \boxed{\displaystyle \widehat g_{ab}=2\pi^2(a+b)^{1/4}(ab)^{3/4}.}
 \label{eq:coupling}
\end{equation}

Elastic scattering of gravitons of arbitrary ranks would suffice to determine all the magnitudes $|\widehat g_{ab}|$. Our derivation requires only the long-range interaction with a D0-brane and also fixes the relative phases.

\paragraph{Universality of the gravitational coupling.}
In fact, within the constituent exchange picture, supersymmetry in inelastic scattering alone implies the universality of the gravitational coupling, leaving only its overall normalization undetermined. Suppose each graviton of rank greater than one has at least one nonvanishing splitting amplitude. Then every composite graviton can emit a D0-brane. Indeed, suppose $A$ is the lowest rank for which $\kappa_{A-1,1}=0$. Since all lower-rank composite gravitons can emit a D0-brane, (\ref{eq:adjacent}) would set each successive splitting amplitude of the rank-$A$ graviton to zero, contrary to our assumption. We can thus choose phases so that $s_n=\kappa_{n,1}>0$ for all $n$, leaving the magnitudes undetermined. For $n\ge2$ the Ward identity~(\ref{eq:interference}) gives
\[
\begin{aligned}
 (n+2,1)&\to(n+1,2) &\qquad \kappa_{n,2}s_n&=s_{n+1}s_1,\\
 (n+3,n)&\to(n+2,n+1) & \kappa_{n+1,2}\kappa_{n,2}^*&=s_{n+2}s_n .
\end{aligned}
\]
Using the first relation at $n$ and $n+1$ in the second gives $s_{n+2}s_1^2/s_n=s_{n+2}s_n$, hence $s_n=s_1$. By~(\ref{eq:adjacent}), $\kappa_{ab}=s_1$ for every split. Thus the same gravitational coupling governs graviton splitting at all longitudinal momenta. By~(\ref{eq:elastic}), a single elastic scattering calculation then fixes the overall normalization, $s_1=1$.

Supersymmetry gives equal weights to the $t$- and $u$-channel poles in~(\ref{eq:answer}). Interestingly, we can also reverse the argument. Imposing this aspect of crossing symmetry gives precisely the Ward identity~(\ref{eq:interference}) and hence, under the nonvanishing assumption above, the universality of the gravitational coupling.
\enlargethispage{1.2\baselineskip}

Table~\ref{tab:summary} summarizes how supersymmetry relates all the splitting amplitudes to the long-range interaction.

\begin{table}[!ht]
\centering
\small
\setlength{\tabcolsep}{3pt}
\renewcommand{\arraystretch}{1.32}
\begin{tabular*}{\linewidth}{@{\extracolsep{\fill}}lcc@{}}
\toprule
Physical result & Amplitude or coupling & Derivation\\
\midrule
Universal polarization rotation &
$\widetilde{\mathbb T}_{FI}=U(\mathbf n',\mathbf n)\,T_{FI}(p,x)$ &
Sec.~\ref{sec:pol}\\[3pt]
Trace and supertrace &
$\displaystyle \ord=\frac{(1+x)^4}{16}T,\quad \partr=\frac{(1-x)^4}{16}T$ &
(\ref{eq:characters})\\[7pt]
Emission of one D0-brane &
$|\widehat g_{A-1,1}|^2=4\pi^4\sqrt A\,(A-1)^{3/2}$ &
(\ref{eq:elastic})\\[3pt]
Relative weight of the two exchanges &
$\displaystyle \frac{U_2}{U_1}=\sqrt{\frac{b'}{a'}}\left(\frac{a-b'}{a-a'}\right)^{3/2}>0$ &
(\ref{eq:relativeweight})\\[7pt]
General splitting $(a+b)\to(a,b)$ &
$\widehat g_{ab}=2\pi^2(a+b)^{1/4}(ab)^{3/4}$ &
(\ref{eq:coupling})\\
\bottomrule
\end{tabular*}
\caption{Graviton splitting from elastic and inelastic scattering. Here $x=\mathbf n'\cdot\mathbf n$ and the ranks in $(a,b)\to(a',b')$ satisfy $a>a'\ge b'>b$. We use labeled daughters, $\widehat g_{ab}=\sqrt{1+\delta_{ab}}\,g_{ab}$, and the phase convention of Section~\ref{sec:recursion}.}
\label{tab:summary}
\end{table}

\endgroup
\newpage
\section{A scattering formalism for Matrix theory}\label{sec:physical}
In Section~\ref{sec:ward} we described longitudinal momentum transfer in terms of graviton splitting and fusion, using supersymmetry to determine the splitting amplitudes. We now return to the BFSS Hamiltonian and develop a general formalism for two-graviton scattering. We specify the incoming and outgoing two-graviton states and sum over \emph{all} intermediate states of Matrix theory. In Section~\ref{sec:propagator} we determine when we can restrict this sum to three freely propagating gravitons.

In Section~\ref{sec:currents}, following Qi~\cite{pieces,tail}, we construct the scattering states and derive an expression for the transition matrix at arbitrary ranks, Eq.~(\ref{eq:transition}). The failure of the asymptotic wave function to satisfy the full equation of motion acts as a current generating the scattered wave. Equation~(\ref{eq:transition}) is valid at arbitrary energy, and the low-energy approximation enters only when we evaluate it for the scattering process of interest here.

In Section~\ref{sec:estimates} we discuss the systematics of the Born--Oppenheimer approximation. We adjust the scattering wave function order by order in $1/\sqrt R$, where $R$ is the mass-weighted separation of the two gravitons. The form of each correction depends sensitively on the spectrum of the supercharge we must invert. Whenever we can invert the supercharge perturbatively, the resulting correction dresses the asymptotic wave function\footnote{Qi~\cite[App.~D.2]{tail} studied the response of the connecting strings to internal motion in $(2,1)$ scattering.}. The component of the current along the zero mode instead contributes to the effective interaction between the two gravitons.

In Section~\ref{sec:scales} we identify the distances that contribute to constituent exchange. The centrifugal barrier suppresses short-distance contributions for $\ell\geq3$, precisely the partial waves we need in Section~\ref{sec:ward}. We can anticipate the relevant scale from the kinematics derived in Section~\ref{sec:exchange}. For an incident wavepacket of characteristic relative momentum $p_0$, the proposed three-graviton intermediate state has an energy deficit of order $p_0^2$. During the corresponding light-cone time of order $1/p_0^2$, the gravitons travel distances of order $1/p_0$. The two daughters of one of the gravitons are separated by a comparable distance, so their relative motion takes place on the time scale of the collision. Retaining this additional soft mode leads to the three-graviton description of Section~\ref{sec:propagator}.

\subsection{From scattering states to the transition matrix}\label{sec:currents}
\enlargethispage{2\baselineskip}
\begingroup\linespread{1.01}\selectfont
Consider a wavepacket of two freely moving gravitons of ranks $a$ and $b$. At large separation we identify their positions with the centers of the two diagonal blocks of the BFSS matrices\footnote{Plefka and Waldron~\cite{pw,pwasym} constructed asymptotic supergraviton states. For their application to graviton scattering see~\cite{psw}. Konechny~\cite{konechny} derived the free Hamiltonian along the flat directions at large separation. Michishita~\cite{michishita} constructed a branch of the continuum for each partition, given normalizable internal states for the blocks. Qi~\cite[Theorem~3.1]{pieces} established asymptotic completeness at fixed $N$ upon including all partitions and all internal bound states of each block.}. On physical states a dynamical supercharge squares to the BFSS Hamiltonian. We can thus calculate the current using only first derivatives with respect to the matrix coordinates. Following Qi~\cite[Apps.~D and~E.5]{tail}, we compare the action of this supercharge on the full matrix wave function with that of the free charge on the wavepacket.

We remove the center of mass and use a Hermitian basis $T_A$ of traceless $N\times N$ matrices with $\tr(T_A T_B)=\delta_{AB}$. Write $X_i=X_i^A T_A$ for the nine matrix coordinates and $P_i^A$ for their conjugate momenta. The superscript $A$ on a commutator likewise denotes its component along $T_A$. The adjoint fermions satisfy $\{\theta_{A\alpha},\theta_{B\beta}\}=\delta_{AB}\delta_{\alpha\beta}$.

\begin{samepage}
We use a real unit spinor $v$ to select a linear combination of the sixteen dynamical supercharges. The full BFSS supercharge corresponding to the free two-graviton supercharge $q_v$ of Section~\ref{sec:pol}~is
\setlength{\abovedisplayskip}{\abovedisplayshortskip}
\begin{equation}
 \label{eq:bfsscharge}
 D_v=\sum_A\theta_A^{\mathsf T}
 \left(\sum_i P_i^A\gamma_i v-
            \sum_{i<j}(\ii[X_i,X_j])^A\gamma_i\gamma_j v\right).
\end{equation}
\end{samepage}
On gauge singlets $D_v^2=H$, the BFSS Hamiltonian, for any real unit spinor $v$. We write $D=D_v$ and $q=q_v$ for the interacting and free charges, respectively.

To represent a free two-graviton wavepacket $f_c$ with ranks $c=(a,b)$ by a matrix wave function, we use the coordinates and measure of Section~\ref{sec:splitting}. For well separated blocks, the off-diagonal modes describe strings stretched between the two blocks. Their frequencies grow linearly with the separation, so we refer to them as fast oscillators. In contrast, the internal modes of a diagonal block can have arbitrarily small excitation energies.

We restrict the two-graviton description to large mass-weighted separations $R=|x_{\rm rel}|$, with $x_{\rm rel}=\sqrt{\mu_{ab}}\,(\mathbf R_1-\mathbf R_2)$. Each block has internal radius $(1+\sum_l\tr Y_l^2)^{1/2}$, where $Y_l$ are the matrices relative to its center of mass. For internal radii $w_1,w_2$ we set $w=\sqrt{w_1^2+w_2^2}$. Since either graviton can be arbitrarily extended, a large separation between their centers of mass does not by itself guarantee that the two gravitons are well separated. We therefore introduce a smooth cutoff function $\chi(w/R)$ which restricts the two-graviton description to configurations with $w\ll R$. It equals one near the origin and vanishes when $w/R$ exceeds a sufficiently small fixed fraction.

Let $b_{(1)},b_{(2)}$ be the normalized internal bound states. For each separation and each choice of internal matrices we use the normalized leading Born--Oppenheimer ground state $\Phi$ of the fast oscillators (Section~\ref{sec:splitting}). We define the map $J_c$ from wavepackets to matrix states~by
\begin{equation}
 J_c[f_c]=\chi(w/R)\Big[\Phi\otimes b_{(1)}\otimes b_{(2)}\otimes f_c+\delta J_c[f_c]\Big].
 \label{eq:channelmap}
\end{equation}
Here the linear map $\delta J_c$ gives the corrections to the leading Born--Oppenheimer wave function. We construct it order by order in $R^{-1/2}$ (Appendix~\ref{app:shell} and Section~S2.2 of~\cite{companion}). Since these corrections vanish as $t\to\pm\infty$, they leave the asymptotic scattering states of Qi~\cite[Eq.~(3.2)]{pieces} unchanged.

\setlength{\abovedisplayskip}{0.31\baselineskip plus 1pt minus 2pt}
\setlength{\belowdisplayskip}{0.31\baselineskip plus 1pt minus 2pt}
\setlength{\belowdisplayshortskip}{0.28\baselineskip plus 1pt minus 2pt}
We now evolve the two-graviton wavepacket with the free Hamiltonian $q^2$ and ask how well its image under $J_c$ satisfies the BFSS Schr\"odinger equation. As in ordinary scattering theory, the mismatch acts as the source for the scattered wave. Since $H=D^2$, we can equivalently formulate the scattering problem using the supercharge. We refer to the corresponding source as the current $\mathcal F_c$.
\begin{equation}
 {\cal F}_c=DJ_c-J_cq,\qquad HJ_c-J_cq^2=D{\cal F}_c+{\cal F}_c q .
 \label{eq:source}
\end{equation}
The derivative of $\chi$ contributes only where $w$ is a fixed fraction of $R$. Since $D$ is first order, this contribution depends only on the bound-state tail itself. Even where $\chi=1$, the internal dynamics of either graviton can contribute to the current, since the internal supercharges also act on $\Phi$. We examine both contributions in Section~\ref{sec:estimates}.

\linespread{1.1}\selectfont
\paragraph{From the current to the scattering amplitude.}\label{par:currenttoamp}
To write the amplitude in terms of the first-order current $\mathcal F_c$, we use the supercharge to generate time evolution. Since it interchanges bosons and fermions, its eigenstates are linear combinations of supersymmetric partners of equal energy. For a free wavepacket $f_c$ supported away from zero momentum we write $f_{c,\pm}=\Pi_\pm f_c$, where $\Pi_\pm=(1\pm q/|q|)/2$ project onto $q=\pm\sqrt E$. On the negative branch $q$ would interchange incoming and outgoing waves. To preserve their direction, we use $\pm q$ for the free evolution and $\pm D$ for the interacting evolution. Since $H=D^2$, the stationary scattering wave functions are unchanged.

For wavepackets, we also have to check that the change in the dispersion relation leaves the asymptotic scattering states unchanged. In Section~S6 of~\cite{companion} we verify this using the large-distance bound~(\ref{eq:outer}). For a wavepacket of characteristic momentum $p_0$, the dispersion relation $E=p^2/2$ sets a light-cone time scale of order $1/p_0^2$. We now use $t$ to parametrize evolution generated by the supercharge. On either branch the free phase $e^{-\ii\sqrt E\,t}=e^{-\ii pt/\sqrt2}$ changes by order one for $t\sim1/p_0$. We therefore rescale time as $\tau=\pm p_0 t$.

As we saw in Section~\ref{sec:spin}, an amplitude of order $p^2$ gives a connected scattering matrix element of order $p_0^9$ between normalized wavepackets. To isolate its leading coefficient we rescale the incoming and outgoing wave functions by a factor of $p_0^{-9/2}$ each. In rescaled time the evolution equation is $\LL\Psi=0$, with $\LL=D/p_0-\ii\partial_\tau$. For either pair of ranks, incoming $c=I=(a,b)$ or outgoing $c=F=(a',b')$, we extend the asymptotic wave function $\Psi_c$ to finite times by evolving $f_{c,\pm}$ freely and then applying $J_c$. Acting on $\Psi_c$ with $\LL$ gives the rescaled current $F_c$
\begingroup
\setlength{\abovedisplayskip}{0.78\baselineskip}
\setlength{\belowdisplayskip}{0.78\baselineskip}
\begin{equation}
 \begin{aligned}
 \Psi_c &= p_0^{-9/2}\,J_c\, e^{-\ii q\tau/p_0}\, f_{c,\pm},\\[4pt]
 F_c &= \LL\Psi_c = p_0^{-11/2}\,\mathcal F_c\, e^{-\ii q\tau/p_0}\, f_{c,\pm}.
 \end{aligned}
 \label{eq:scaled}
\end{equation}
The subscripts $\mathrm{in}$ and $\mathrm{out}$ on $\Psi_c$ and $F_c$ refer to the incoming and outgoing wavepackets, respectively. We propagate the current forward in time on both branches. In terms of the rescaled time $\tau=\pm p_0 t$, this means $\tau>\tau'$ on the positive branch and $\tau<\tau'$ on the negative branch. The retarded propagator is therefore
\begin{equation}
 ({\cal U}_\pm F_c)(\tau)=\int_{\pm(\tau-\tau')>0}
          \exp[-\ii D(\tau-\tau')/p_0]F_c(\tau')\,\dd\tau' .
 \label{eq:retarded}
\end{equation}
\endgroup
\setlength{\abovedisplayskip}{0.58\baselineskip plus 1pt minus 1pt}
\setlength{\belowdisplayskip}{0.58\baselineskip plus 1pt minus 1pt}
\setlength{\belowdisplayshortskip}{0.48\baselineskip plus 1pt minus 1pt}
The operator $\mathcal U_\pm$ evolves the current $F_c$ from each earlier time $t'$ to $t$ with the full interacting supercharge $\pm D$ and sums these contributions. The scattered wave is the part of the exact solution $\Psi$ generated by the incoming current,
\[
 \Psi_{\mathrm{sc}}=\Psi-\Psi_{\mathrm{in}}=\mp\ii{\cal U}_\pm F_{\mathrm{in}}.
\]
Since $\LL{\cal U}_\pm F_{\mathrm{in}}=\mp\ii F_{\mathrm{in}}$, we have $\LL\Psi_{\mathrm{sc}}=-F_{\mathrm{in}}$. Thus $\LL\Psi=0$, and the retarded boundary condition ensures that $\Psi$ approaches $\Psi_{\mathrm{in}}$ as $t\to-\infty$.

To calculate $S-\one$ we project the scattered wave onto the outgoing asymptotic wave function. The overlap $\langle\Psi_{\mathrm{out}},\Psi_{\mathrm{sc}}\rangle$ vanishes at early times. At late times the projection of $\Psi$ gives the matrix element of $S$, while that of $\Psi_{\mathrm{in}}$ gives the free overlap. Their difference gives the matrix element of $S-\one$ (with a factor $p_0^{-9}$ from rescaling both wave functions).

We can calculate this change without explicitly determining the late-time behavior of the scattered wave. As in \cite[Eq.~(E.4)]{tail}, we integrate the time derivative of the overlap. Using $\LL\Psi_{\mathrm{out}}=F_{\mathrm{out}}$, $\LL\Psi_{\mathrm{sc}}=-F_{\mathrm{in}}$ and the Hermiticity of $D$, we find
\[
 \frac{\dd}{\dd\tau}\langle\Psi_{\mathrm{out}},\Psi_{\mathrm{sc}}\rangle
 =-\ii\big(
 \langle\Psi_{\mathrm{out}},F_{\mathrm{in}}\rangle+
 \langle F_{\mathrm{out}},\Psi_{\mathrm{sc}}\rangle\big).
\]
We use double brackets for the time integral of the inner product,
\[
 \pair{u}{v}=\int_{-\infty}^{\infty}\dd\tau\,\langle u(\tau),v(\tau)\rangle ,
\]
where the inner product is antilinear in $u$. Substituting $\Psi_{\mathrm{sc}}$ and integrating from early to late times, with the limits in $\tau$ reversed on the negative branch, we obtain
\begin{equation}
 p_0^{-9}\langle f_{\mathrm{out},\pm},(S-\one) f_{\mathrm{in},\pm}\rangle
   =\mp\ii\pair{\Psi_{\mathrm{out}}}{F_{\mathrm{in}}}-\pair{F_{\mathrm{out}}}{{\cal U}_\pm F_{\mathrm{in}}}.
 \label{eq:one}
\end{equation}
The two terms in (\ref{eq:one}) depend separately on how we extend the asymptotic wave functions to finite times. For a variation $\delta\Psi_{\mathrm{out}}$ that vanishes at both endpoints, we use $\delta F_{\mathrm{out}}=\LL\,\delta\Psi_{\mathrm{out}}$ and integrate by parts to see that the two changes cancel (Section~S6 of~\cite{companion}). Thus the exact amplitude is independent of this extension.

To extract $\mathbb T$ we substitute (\ref{eq:scaled}) in (\ref{eq:one}) and change variables from $\tau$ back to $t$. The explicit powers of $p_0$ cancel. The integral over $t$ gives $2\pi\delta(\sqrt{E'}-\sqrt E)=4\pi\sqrt E\,\delta(E'-E)$. In the second term the incoming current creates an intermediate state at $t'$ and the outgoing current absorbs it at $t$. Here we integrate over $t$ at fixed propagation time $\Delta t=t-t'>0$. As in time-ordered perturbation theory, the integral over $\Delta t$ gives the energy denominator,
\[
 \int_0^\infty\dd(\Delta t)\,e^{\ii(\sqrt E\mp D+\ii 0)\Delta t}
 =\frac{\ii}{\sqrt E\mp D+\ii 0}.
\]
Since $S$ conserves $q$, the incoming and outgoing signs agree. Comparing with the definition $S-\one=-2\pi\ii\delta(E'-E)\mathbb T$ in Section~\ref{sec:spin}, we find
\begin{equation}
 \boxed{\displaystyle \mathbb T_{FI}(\mathbf p',\mathbf p)
 =2\sqrt E\sum_{\pm}\Pi_{\pm,F}
 \left[\pm J_F^\dagger\mathcal F_I
 +\mathcal F_F^\dagger\frac{1}{\sqrt E\mp D+\ii 0}\mathcal F_I
 \right]_{\mathbf p',\mathbf p}\Pi_{\pm,I}.}
 \label{eq:transition}
\end{equation}
Here $\Pi_{\pm,I}$ and $\Pi_{\pm,F}$ project onto $q=\pm\sqrt E$ at $\mathbf p$ and $\mathbf p'$, respectively. As in Section~\ref{sec:spin}, we integrate (\ref{eq:transition}) against the incoming and outgoing wavepackets. Note the formal similarity to the Lippmann--Schwinger expression $\mathbb T=V+V(E-H+\ii 0)^{-1}V$ for potential scattering\footnote{For two D0-branes, Plefka and Waldron~\cite[Eq.~(4.20)]{pwasym} used the Lippmann--Schwinger expansion and Bajaj and Lin~\cite[Sec.~2.2.2]{bl} used the full Hamiltonian resolvent. In a matrix model with four supercharges, Qi~\cite[Eqs.~(4.4)--(4.5)]{conversion} related transmission between distinct channels to the Hamiltonian resolvent between two currents.}. Equation~(\ref{eq:transition}) extends Qi's treatment of elastic $(2,1)$ scattering~\cite[Eq.~(E.4) and App.~E.5.1]{tail} to inelastic scattering of gravitons of arbitrary ranks. The same formalism applies to the scattering of any number of gravitons, as we show in Section~S6 of~\cite{companion}.

The first term describes a direct transition. In inelastic scattering, we can choose the cutoffs with disjoint supports, so this term vanishes (Section~\ref{sec:pairing}). We must then identify the leading contribution to the second term, which describes propagation between the two currents through the full spectrum of Matrix theory.

\endgroup
\subsection{Scattering of extended gravitons}\label{sec:estimates}
\enlargethispage{2.4\baselineskip}
\begingroup\linespread{1.01}\selectfont
Virtual excitations of the connecting strings and internal excitations of the gravitons can both contribute to the current. After estimating the splitting current, we consider the \emph{dressing} of the scattering state by these excitations and the \emph{effective interaction} they induce.

To calculate the current in (\ref{eq:source}) we write $J_c[f_c]=\chi\widetilde J_c[f_c]$, where $\widetilde J_c[f_c]$ is given by (\ref{eq:channelmap}) with $\chi=1$. Since $q$ acts on $f_c$ before we apply $J_c$, only $D$ differentiates $\chi$. Thus
\begin{equation}
 \boxed{\displaystyle
 \mathcal F_c[f_c]=
 \underbrace{[D,\chi]\,\widetilde J_c[f_c]}_{\text{splitting current}}
 +\underbrace{\chi\big(D\widetilde J_c[f_c]-\widetilde J_c[q f_c]\big)}_{\text{interior current}} .}
 \label{eq:currentdecomposition}
\end{equation}
In $(2,1)$ scattering Qi~\cite[App.~D.1]{tail} calls the first term the \emph{cutoff current}. It is nonzero only where $\chi$ varies, which requires that the internal radius of at least one graviton be a fixed fraction of $R$. The second term can contribute even when both gravitons are small compared with $R$. Extending Qi's analysis~\cite[Apps.~D.2 and D.3]{tail} to arbitrary ranks, we ask whether this interior current can compete with constituent exchange, which as we will see follows from the splitting current alone.

\paragraph{The splitting current.}\label{sec:splitcurrent}
As we saw in Section~\ref{sec:splitting}, the leading tail of each normalized bound state describes its splitting into two widely separated daughter gravitons. At separations of order $R$ between the daughters, the bound-state wave function falls off as $R^{-9}$ by (\ref{eq:tail}). Integrating over the nine relative coordinates gives a norm of order $R^{-9/2}$. Differentiating the cutoff supplies an additional factor of $R^{-1}$, so the splitting current is at most of order $R^{-11/2}$. At the characteristic scattering distance $R\sim1/p_0$ it gives an order-one contribution to the rescaled current $F_c$ in (\ref{eq:scaled}). Recall from Section~\ref{sec:spin} that an order-one contribution to the rescaled matrix element in (\ref{eq:one}) corresponds to a scattering amplitude of order $p^2$, the order we are interested in.

The contribution we are after is the overlap of the two splitting currents after propagation. As we will see, its physical interpretation is constituent exchange. In Section~\ref{sec:propagator} we argue that this overlap gives the leading contribution to longitudinal momentum transfer in the partial waves $\ell\ge3$. Fortunately, those are the only partial waves we need for the arguments in Section~\ref{sec:ward}.

\paragraph{The Born--Oppenheimer expansion.}\label{sec:boapprox}\label{sec:powercount}
At a separation $R\sim1/p_0$ a graviton of size $\rho\ll R$ is small compared with the wavelength of the incident wave. We might therefore naively expect the internal structure of the gravitons to matter only when one of them splits, as in the constituent exchange picture of Section~\ref{sec:ward}. However, we need a more systematic analysis, since the frequencies of the strings joining the two gravitons depend on their internal configurations as well as on the separation of their centers. The issue is whether the interior current can compete with the splitting current.

Let $\widetilde J_c^{(0)}$ be the Born--Oppenheimer term in (\ref{eq:channelmap}) with $\chi=1$. With $\widetilde J_c=\widetilde J_c^{(0)}+\delta J_c$, we can adjust the interior current to a given order if we can solve
\[
 D\,\delta J_c[f_c]-\delta J_c[q f_c]
 =-\Big(D\widetilde J_c^{(0)}[f_c]-\widetilde J_c^{(0)}[q f_c]\Big).
\]
We work perturbatively in $1/\sqrt{R}$ at fixed internal sizes, where $R$ is the mass-weighted separation between the centers of the two gravitons.

At each order we ask which components of the interior current we can absorb into the dressing $\delta J_c[f_c]$ and whether the required correction stays small. Both questions depend on the spectrum of the supercharge we have to invert. Since its square is the corresponding Hamiltonian, its inverse gives a factor of $1/\sqrt\Delta$ at excitation energy $\Delta>0$. The large string excitation gap suppresses the dressing, whereas the low-energy continuum of internal excitations could enhance it. We will see in Section~\ref{sec:dressing} that the bound-state wave function falls off rapidly enough for the dressing to remain perturbatively small.

With the strings in their ground state, the product of the two bound states is a zero mode of the internal supercharge. We cannot absorb this component of the current along the zero mode into a dressing of the internal wave function. This component enters the equation for the relative motion of the gravitons and can thus be interpreted as an effective interaction (Section~\ref{sec:boundprojection}). In Appendix~\ref{app:osc} we check that this same description of the scattering states reproduces the familiar $v^4/r^7$ interaction between gravitons.

Writing $b=b_{(1)}\otimes b_{(2)}$, the leading Born--Oppenheimer term in (\ref{eq:channelmap}) is
\[
 \widetilde J_c^{(0)}[f_c]=\Phi\otimes b\otimes f_c .
\]

Here $b$ is the product of the internal bound states and $f_c$ describes the relative motion and polarizations. The oscillator supercharge annihilates $\Phi$ for commuting internal matrices. For noncommuting matrices this holds through first order in $Y/R$ (Appendix~\ref{app:shell}).

For each matrix $X_i$ we write $X_i=C_i+Y_i+W_i$, where $C_i$ gives the center of each block times the identity, $Y_i$ is traceless within each block and $W_i$ contains both off-diagonal blocks. We split the conjugate momenta $P$ and fermions $\theta$ accordingly. Since $C_i$ is proportional to the identity within each block, it commutes with $C_j$ and $Y_j$. The commutator in (\ref{eq:bfsscharge}) therefore reduces to
\[
 [X_i,X_j]=
 \underbrace{[Y_i,Y_j]}_{[Y,Y]}
 +\underbrace{[C_i,W_j]-[C_j,W_i]}_{[C,W]}
 +\underbrace{[Y_i,W_j]-[Y_j,W_i]}_{[Y,W]}
 +\underbrace{[W_i,W_j]}_{[W,W]} .
\]
Using these abbreviations and suppressing the spinor and color contractions, we write the supercharge schematically as
\begin{equation}
 D\sim
 \underbrace{\theta_C P_C}_{q}
 +\underbrace{\theta_Y(P_Y-\ii[Y,Y])}_{D_b}
 +\underbrace{\theta_W(P_W-\ii[C,W])}_{\sqrt R\,D_{\rm fast}}
 -\ii\theta_W[Y,W]-\ii(\theta_C+\theta_Y)[W,W] .
 \label{eq:chargeblocks}
\end{equation}
Here $q$ is the free supercharge for the relative motion, $D_b$ is the sum of the internal supercharges of the two blocks and $D_{\rm fast}$ is the rescaled supercharge of the fast oscillators. The factor $\sqrt R$ comes from the oscillator frequency, which equals the physical separation of the block centers, $R/\sqrt{\mu_{ab}}$. Recall that $R$ is the mass-weighted separation defined in Section~\ref{sec:currents}. Between low oscillator levels $W$ is of order $R^{-1/2}$, so both $P_W$ and $[C,W]$ are of order $\sqrt R$. The $[Y,W]$ term accounts for the dependence of the string frequencies on the positions of the endpoints within each block. The $[W,W]$ term couples the relative and internal fermions to fluctuations of the strings and can create a pair of fast bosonic excitations.

Starting with $\delta J_c=0$, we expand the interior current in powers of $R^{-1/2}$ at fixed internal radius $\rho$. In calculating the amplitude, however, we integrate over radii up to order $R$. In Section~\ref{sec:scales} we examine whether the growth of the coefficients with $\rho$ can compensate the suppression by powers of $R$.

At fixed $\rho$, $Y$ and $P_Y$ are of order one, while $P_C$ is of order $R^{-1}$ and $W$ of order $R^{-1/2}$. The five terms in (\ref{eq:chargeblocks}) thus have the leading orders
\[
 q\sim R^{-1},\qquad D_b\sim 1,\qquad
 \sqrt R\,D_{\rm fast}\sim R^{1/2},\qquad
 [Y,W]\sim R^{-1/2},\qquad [W,W]\sim R^{-1}.
\]

To justify the constituent exchange picture of Section~\ref{sec:ward} we must calculate the interior current through order $R^{-11/2}$, the order of the splitting current.

\enlargethispage{0.9\baselineskip}
\subsubsection{Dressing of the scattering states}\label{sec:dressing}

\paragraph{Virtual string excitations.}
Consider first the component of the interior current that excites the strings joining the two gravitons. We adjust the correction $\delta J_c$ in this sector by inverting the fast supercharge $\sqrt R\,D_{\rm fast}$ of (\ref{eq:chargeblocks}) on the excited oscillator states. To leading order each quantum has energy $R/\sqrt{\mu_{ab}}$. The excitation gap thus grows linearly with $R$, and the inverse supercharge is of order $R^{-1/2}$. A term of order $R^{-1/2}$ on the right hand side of the equation for $\delta J_c$ would require a correction of order $R^{-1}$ to the wave function. With our choice of the leading Born--Oppenheimer wave function, the interior current vanishes through order $R^{-1/2}$, so no such correction is needed.

We evaluate the interior current at each successive order using the wave function obtained at the previous step. Let $r_{v,j}^{\mathrm{exc}}$ be the coefficient of $R^{-j}$ in the part of this current that excites the off-diagonal oscillators. We include the factor $R^{-j-1/2}$ in the corresponding correction $J_{j+1/2}^{\mathrm{exc}}$ to the wave function. The first nonvanishing interior current, $R^{-1}r_{v,1}^{\mathrm{exc}}$, always involves excitations of the off-diagonal oscillators, possibly accompanied by internal excitations of the gravitons (\hyperref[par:firstvirtual]{Appendix~\ref*{app:shell}}). We thus obtain
\[
 D\widetilde J_c^{(0)}-\widetilde J_c^{(0)}q
   = R^{-1}r_{v,1}^{\mathrm{exc}}+O(R^{-3/2}),\qquad
 J_{3/2}^{\mathrm{exc}}=-R^{-3/2} D_{\rm fast}^{-1} r_{v,1}^{\mathrm{exc}} .
\]

We single out $R^{-3/2}r_{v,3/2}^{\mathrm{exc}}$ because it is the first term sensitive to the \emph{momenta} of the string endpoints. It excites one boson and one fermion of the connecting strings (\hyperref[par:internalmotion]{Appendix~\ref*{app:shell}}). The excitation energy is $\Delta=2R/\sqrt{\mu_{ab}}$, so we obtain
\begin{equation}
 J_2^{\mathrm{exc}}=-\frac{\sqrt{\mu_{ab}}}{2R^2}\,D_{\rm fast} r_{v,3/2}^{\mathrm{exc}} .
 \label{eq:row}
\end{equation}
The leading Born--Oppenheimer wave function follows the instantaneous positions of the string endpoints. In (\ref{eq:row}) the terms in the current proportional to $P_Y b$ determine the response of the strings to the motion of their endpoints. Motion along the string changes its length and hence its frequency, exciting a pair of bosons. Transverse motion changes its orientation, rotating the occupied fermionic states and exciting a pair of fermions.

\begin{samepage}
To estimate the size of this correction, consider a parent graviton whose daughters are a distance of order $\rho$ apart, with $1\ll\rho\ll R$. The strings joining its two daughters have frequency of order $\rho$ and zero-point momentum of order $\sqrt\rho$. Over this range of separations the interior current has norm $\|R^{-3/2}r_{v,3/2}^{\mathrm{exc}}\|\sim R^{-3/2}\sqrt\rho\,\rho^{-9/2}$, larger than the splitting current by a factor of order $(R/\rho)^4$.

At first sight, this calls into question our identification of constituent exchange as the leading contribution to the scattering amplitude. The resolution lies in the large excitation energy of the strings joining the two scattering gravitons. In (\ref{eq:row}) we divide the norm of the current by $\sqrt{\Delta}\sim\sqrt R$, obtaining $\|J_2^{\mathrm{exc}}\|\sim R^{-2}\rho^{-4}$. The correction to the leading Born--Oppenheimer wave function is thus only of relative order $\sqrt\rho/R^2$. Physically, the strings joining the two scattering gravitons are so stiff that they respond very little even to the large fluctuations in the momenta of their endpoints.
\par\end{samepage}

The large excitation gap allows us to continue this procedure through the required order in $1/\sqrt R$ (Appendix~\ref{app:shell}). Although we have used a single supercharge to determine the dressing, the same dressing of the excited strings works for all sixteen. Indeed, the supersymmetry algebra implies that any remaining mismatch for the other fifteen supercharges at the same order must be annihilated by $D_{\rm fast}$. Since $D_{\rm fast}$ is invertible on the excited oscillator states, this mismatch must vanish (Section~S2.2 of~\cite{companion}).

\paragraph{Internal excitations of the gravitons.}
We now consider the component of the current in which the connecting strings are unexcited. In this sector the internal supercharge $D_b$ is gapless, and the size of the dressing depends on the coupling to the low-energy continuum. We expect the current to couple only weakly to the softest internal excitations of the gravitons. To see why, we decompose the interior current into contributions from different ranges of internal separation. Consider the contribution from the tail of one graviton when its two daughters are a distance of order $\rho$ apart and the other graviton is in its bound state. At large separation the two daughters move freely to leading order. A wave localized at separations of order $\rho$ has characteristic relative momentum $k\sim 1/\rho$, so $\Delta\sim 1/\rho^2$ and $1/\sqrt{\Delta}\sim\rho$. Since we have restricted the internal separation to a finite range, the Fourier transform of this contribution to the current is regular at $k=0$. The nine-dimensional phase space $k^8\,\dd k$ therefore more than compensates for the factor $1/\Delta\propto 1/k^2$ in the squared norm of the dressing.

In the interacting theory we find the same scaling. Once we project out the product $b$ of the two bound states, the enhancement of the dressing by the inverse supercharge is at most of order $\rho$ (Section~S2.1 of~\cite{companion}). This remains true when both gravitons are excited, since their excitation energies add. At any fixed rank the falloff of the bound-state wave function more than compensates for this enhancement. Indeed the relative motion of two daughters is always nine-dimensional, and configurations with three or more widely separated daughters are further suppressed (Sections~S1.4 and S2.5 of~\cite{companion}).

\subsubsection{The effective interaction}\label{sec:boundprojection}
\begin{samepage}
We now project the interior current onto the zero mode $b$ that we excluded in calculating the dressing. With the overall center-of-mass motion factored out, the only remaining degrees of freedom in this sector are the relative motion of the two centers of mass and its fermionic superpartners. Since we have already subtracted the free evolution generated by $q$ in (\ref{eq:currentdecomposition}), any surviving term gives rise to an effective interaction between the gravitons.\par\end{samepage}

The first potential correction to the relative motion is a modification of the kinetic energy, or equivalently of the metric on the moduli space of the two gravitons. This effect can be absorbed into a redefinition of the radial coordinate of the relative motion. For arbitrary fixed ranks $a$ and $b$, the required shift in the physical separation $r=R/\sqrt{\mu_{ab}}$ is $\delta r=N/(2r^2)$, where $N=a+b$ (Eqs.~(S2.27)--(S2.29) of~\cite{companion}). The metric thus remains flat through order $1/r^3$. Since the shift vanishes at infinity, it produces no scattering by itself. It~does,~however, change the phase of the wave function at finite separation, which we must account for consistently when calculating the long-range interaction in \hyperref[deriv:dressingforce]{Appendix~\ref*{app:osc}}. For example, omitting this phase in scattering from a D0-brane would give a spurious contribution quadratic in the rank of the other graviton, spoiling the expected additivity of the long-range interaction.

Recall that the splitting current is of order $R^{-11/2}$. At fixed internal size only integer powers of $1/R$ survive projection onto the oscillator ground state, so $R^{-5}$ is the last order at which the interior current can compete with the splitting current. After the radial shift, supersymmetry, spin and parity exclude an additional term without derivatives in the projected supercharge through order $R^{-5}$, as we explain in \hyperref[deriv:parallel]{Appendix~\ref*{app:shell}}. As a consistency check, we also verify that the terms involving the internal structure of both gravitons vanish upon projection onto the two bound states (Section~S4.3 of~\cite{companion}).

We conclude that at a fixed internal size, the dressing and the radial shift discussed in this subsection leave the constituent exchange picture of Section~\ref{sec:ward} intact.

\subsection{The length scales of constituent exchange}\label{sec:scales}
In calculating the amplitude we integrate over both the sizes of the gravitons and their separation. Even when their centers are far apart, the interior current can compete with the splitting current if the internal radius of either graviton is sufficiently large. At small separations the Born--Oppenheimer expansion itself is unreliable. We therefore need to determine which configurations dominate the scattering at low energy.

\paragraph{The internal size of the gravitons.}\label{sec:surviving}
As the separation $R$ increases, the cutoff $\chi(w/R)$ admits configurations in which either graviton has a larger internal radius. For two daughters a distance $\rho$ apart, the characteristic relative momentum is $k\sim 1/\rho$, while the ground-state momentum fluctuations of the strings joining them grow as $\sqrt{\rho}$ (Section~\ref{sec:dressing}). Our bound on the first omitted term in the interior current allows for these fluctuations and scales as $R^{-6}\sqrt{\rho}=R^{-11/2}\sqrt{\rho/R}$. At fixed $\rho$ this is subleading to the splitting current of order $R^{-11/2}$. However, in calculating the scattering amplitude we integrate over internal radii up to order $R$, where our bound no longer guarantees suppression. We show in Appendix~\ref{app:shell} that even the sum over all intermediate sizes gives a negligible contribution if the largest internal radius we include grows more slowly than $R$. Thus the interior current can compete with the splitting current only when the separation between the daughters of at least one graviton is comparable to $R$. This leads to the picture of constituent exchange that we develop in Section~\ref{sec:propagator}.

\paragraph{The separation between the gravitons.}\label{sec:shortdistance}
For $R\ll1/p_0$ the centrifugal barrier suppresses the incident partial wave by $(p_0R)^\ell$. In estimating the current we can lose one power from the supercharge projection and another from the growth of the current at short distances (Appendix~\ref{app:propagation}). For $\ell\ge3$ the resulting bound of order $(p_0R)^{\ell-2}$ still suppresses short distances\footnote{In elastic $(2,1)$ scattering Qi~\cite[Apps.~D.3 and E.5]{tail} bounded the contribution of repeated interactions for $\ell\ge4$.}. For the quadrupole ($\ell=2$) the bound gives no suppression. Indeed, the two gravitons can couple through the spin-two tensor in (\ref{eq:tail}) to a single graviton at threshold. In Section~\ref{sec:ward} we use the suppression at $\ell=3$ directly to isolate the cubic term in (\ref{eq:cubic}) and determine the splitting strengths without input from the quadrupole. In Section~\ref{sec:singlegraviton} we calculate the contribution of the single graviton to this partial wave.

\begin{samepage}
Recall that $p_0$ is the characteristic relative momentum of the incident wavepacket. At large separations, the falloff of the bound-state wave function suppresses configurations in which the daughters are separated by a distance comparable to $R$. As we show in Appendix~\ref{app:propagation}, this suppresses the contribution from $R\gg1/p_0$. Thus in constituent exchange both the separation of the scattering gravitons and that of the two daughters are of order the incident wavelength. The effective description required for this regime is developed in the next section.\par\end{samepage}

\endgroup

\newpage
\section{The three-graviton description of constituent exchange}\label{sec:propagator}
Consider the process
\[
 \mathrm{(A+B)+C\to A+(B+C)} ,
\]
where $\mathrm A$, $\mathrm B$ and $\mathrm C$ denote gravitons of arbitrary rank and parentheses denote a bound pair. The incoming graviton $\mathrm{(A+B)}$ splits into $\mathrm A$ and $\mathrm B$. The exchanged graviton $\mathrm B$ then binds to the spectator $\mathrm C$. Between splitting and fusion we follow the motion of all three gravitons.

As we saw in Section~\ref{sec:scales}, for partial waves $\ell\ge3$ the leading contribution comes from configurations in which $\mathrm A$ and $\mathrm B$ are separated by a distance of order the incident wavelength. At a fixed separation $\rho$ of the two daughters, the kinetic energy of their relative motion is of order $1/\rho^2$, large compared with the collision energy of order $p_0^2$ as $p_0\to0$. At $\rho\sim1/p_0$, however, the two energies are comparable and the daughters move relative to each other on the time scale of the collision. We must therefore retain their relative motion as an additional soft mode, alongside the motion of their center of mass relative to the spectator. In this section, starting from the general scattering formalism of Section~\ref{sec:physical}, we show how including this soft mode leads to an effective three-graviton description of constituent exchange.

In Section~\ref{sec:pairing} we construct the effective three-graviton description of the incoming and outgoing states, assuming free propagation between splitting and fusion. We thus obtain an expression for the transition matrix in terms of the two bound-state tails, Eq.~(\ref{eq:effectiveT}). In Section~\ref{sec:contact} we evaluate this expression and recover two local three-graviton vertices connected by the propagator of a single virtual graviton.

In Section~\ref{sec:common} we examine the validity of this effective description. We show that the splitting amplitude, including its phase, is independent of the spectator and that the physical splitting current reproduces the amplitude inferred from the bound-state tail. We further argue that free three-graviton propagation gives the leading exchange amplitude for $\ell\ge3$, despite the possibility of further breakup at arbitrarily low energy.

\subsection{The effective three-graviton description}\label{sec:pairing}
We now determine how the additional soft mode enters the effective supercharge. In our example, we denote by $y$ the separation of $\mathrm A$ and $\mathrm B$ and by $z$ the position of their center of mass relative to $\mathrm C$. Both coordinates are mass-weighted as in Section~\ref{sec:exchange} and measured in units of $1/p_0$. Assuming that the three gravitons propagate freely between splitting and fusion, as we justify in Section~\ref{sec:common}, we add the free supercharge for motion in $y$ to that for motion in $z$. We denote the sum by $D^{(3)}$. Here and below, the superscript $(3)$ denotes a quantity in the effective three-graviton description. The two terms anticommute, so $(D^{(3)})^2=-(\nabla_y^2+\nabla_z^2)/2$.

The incoming cutoff in (\ref{eq:channelmap}) selects configurations in which $\mathrm A$ and $\mathrm B$ are much closer to each other than to $\mathrm C$. The outgoing cutoff similarly selects configurations in which $\mathrm B$ and $\mathrm C$ are much closer to each other than to $\mathrm A$. We can therefore choose the two cutoffs to have disjoint supports. The same argument applies to any inelastic process, since at least one outgoing graviton must contain constituents of both incoming gravitons. The direct term $J_F^\dagger\mathcal F_I$ in (\ref{eq:transition}) thus vanishes.

The same configuration of three gravitons can nevertheless occur in both bound-state tails. Forward propagation of the incoming splitting current $F_{\rm in}^{(3)}$ restores the missing part $H_{\rm in}$ of the incoming tail, in particular the configurations we would interpret as $\mathrm B$ binding to $\mathrm C$. On the support of the outgoing splitting current $F_{\rm out}^{(3)}$, the restored tail coincides with the full incoming bound-state tail. The leading exchange amplitude thus reduces to an overlap of the two bound-state tails (Fig.~\ref{fig:missingtail}).

\begingroup
\par\smallskip\vspace{9pt}\noindent
\begin{minipage}{\linewidth}
\makeatletter\def\@captype{figure}\makeatother
\centering
\definecolor{retained}{RGB}{43,49,54}
\definecolor{tailturquoise}{RGB}{0,174,163}
\definecolor{currentorange}{RGB}{223,74,28}
\begin{tikzpicture}[font=\small,
   axis/.style={draw=ink!70,line width=.55pt,-{Stealth[length=4pt,width=4pt]}},
   guide/.style={draw=currentorange!80,line width=.5pt,densely dashed},
   wave/.style={line width=1.25pt,line cap=round},
   lab/.style={inner sep=1.5pt}]
\fill[currentorange!15] (1.95,0) rectangle (3.35,2.09);
\foreach \x in {1.95,3.35} \draw[guide] (\x,0)--(\x,2.09);
\draw[currentorange,line width=1pt] (1.95,2.09)--(3.35,2.09);
\draw[axis] (0,0)--(6.45,0);
\draw[axis] (0,0)--(0,2.53);
\draw[wave,retained] plot[domain=.10:1.95,samples=35] (\x,{2.34*exp(-.335*\x)})
  -- plot[domain=1.95:3.35,samples=45] (\x,{2.34*exp(-.335*\x)*(.5+.5*cos(180*(\x-1.95)/1.4))});
\draw[wave,tailturquoise] plot[domain=1.95:3.35,samples=45] (\x,{2.34*exp(-.335*\x)*(.5-.5*cos(180*(\x-1.95)/1.4))})
  -- plot[domain=3.35:6.16,samples=40] (\x,{2.34*exp(-.335*\x)});
\node[lab,text=currentorange!82!black] at (2.65,2.41) {Current $F_{\rm in}^{(3)}$};
\node[lab,align=center,text=retained] at (.91,.76) {Retained\\tail};
\node[lab,text=tailturquoise!67!black] at (4.93,1.12) {Missing tail $H_{\rm in}$};
\node[lab] at (3.22,-.32) {Daughter separation $|y|$};
\node at (3.22,-.90) {(a) Splitting of a graviton};
\begin{scope}[xshift=7.6cm]
\fill[currentorange!15] (4.27,.36) rectangle (4.92,2.16);
\foreach \x in {4.27,4.92} \draw[guide] (\x,.36)--(\x,2.16);
\foreach \x in {0,6.1} \draw[ink!38,densely dotted] (\x,0)--(\x,2.04);
\draw[ink!30,thin] (0,.55)--(6.1,.55);
\fill[retained] (0,1.9)--(1.18,1.9)--(1.83,2.1)--(0,2.1)--cycle;
\fill[tailturquoise] (1.18,1.9)--(6.1,1.9)--(6.1,2.1)--(1.83,2.1)--cycle;
\draw[white,line width=.9pt,line cap=butt] (1.18,1.9)--(1.83,2.1);
\fill[retained] (6.1,.45)--(4.92,.45)--(4.27,.55)--(4.92,.65)--(6.1,.65)--cycle;
\draw[currentorange,line width=1pt] (4.27,.36)--(4.92,.36);
\node[lab] at (1.56,2.45) {Incoming $(\mathrm{A+B})$};
\node[lab,text=tailturquoise!67!black] at (4.595,2.47) {$H_{\rm in}$};
\node[lab] at (1.61,.9) {Outgoing $(\mathrm{B+C})$};
\draw[ink!75,thin,-{Stealth[length=3pt,width=3pt]}] (3.18,.9)--(3.52,.9)--(4.21,.58);
\node[lab,text=currentorange!82!black] at (3.44,1.51) {$F_{\rm out}^{(3)}$};
\draw[currentorange,thin,-{Stealth[length=3.5pt,width=3.5pt]}] (3.84,1.45)--(4.59,.66);
\draw[axis] (0,0)--(6.45,0);
\foreach \x/\name in {0/A,6.1/C}{
 \fill[ink] (\x,0) circle (1.55pt);
 \node[lab] at (\x,-.32) {$\mathrm{\name}$};}
\node[lab] at (3.05,-.32) {Position of $\mathrm B$};
\node at (3.05,-.90) {(b) Constituent exchange};
\end{scope}
\end{tikzpicture}
\par\vspace{-4pt}
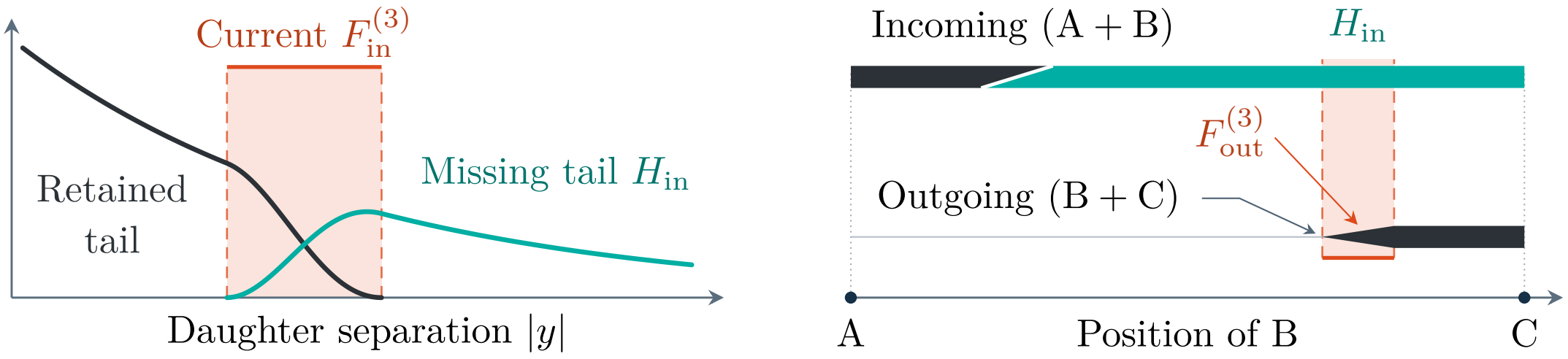
\caption{(a) The cutoff retains part of the tail of $\mathrm{(A+B)}$ (black) and removes $H_{\rm in}$ (turquoise). The incoming splitting current $F_{\rm in}^{(3)}$ lies in the red band where the cutoff varies. (b) With $\mathrm A$ and $\mathrm C$ fixed, the incoming and outgoing cutoffs are chosen to have disjoint support (black). Forward propagation restores $H_{\rm in}$, the missing part of the incoming wave function tail. Its overlap with the outgoing current $F_{\rm out}^{(3)}$ in the red band describes constituent exchange.}
\label{fig:missingtail}
\end{minipage}\par\smallskip\vspace{6pt}
\endgroup

\begingroup\interlinepenalty=10000
Where the daughters are well separated, the bound-state tail~(\ref{eq:tail}) satisfies the free equation of motion (\hyperref[deriv:pair]{Appendix~\ref*{app:propagation}}). Since the retained and missing parts of the tail carry complementary cutoff factors $\chi$ and $1-\chi$, they give rise to equal and opposite currents. With $\LL^{(3)}=D^{(3)}-\ii\partial_\tau$, we have
\begin{equation}
 \LL^{(3)}H_{\rm in}=-F_{\rm in}^{(3)} .
 \label{eq:open}
\end{equation}
\endgroup
Let $\mathcal U_\pm^{(3)}$ denote the free three-graviton retarded propagator. The solution of~(\ref{eq:open}) that vanishes at early times is $H_{\rm in}=\mp\ii\mathcal U_\pm^{(3)}F_{\rm in}^{(3)}$.

The overlap of the restored incoming tail with the outgoing splitting current measures the transition flux across the outgoing cutoff. Moving this cutoff sweeps out a region in which both bound-state tails satisfy the same free equation of motion. The flux is therefore unchanged, and the amplitude is independent of the choice of cutoffs, provided their supports remain disjoint (Section~S1.5 of~\cite{companion}).

To relate this overlap to the physical scattering amplitude, we return to the time-dependent expression~(\ref{eq:one}) for the scattering matrix. For inelastic scattering only the propagation term contributes to the rescaled matrix element of $S-\one$. In Section~\ref{sec:common} we argue that neither the spectator nor the dressing of the scattering states modifies the splitting amplitudes at leading order, and that the three intermediate gravitons propagate freely, despite the possibility of further breakup. Thus, for $\ell\geq3$, as $p_0\to0$,
\begin{equation}
 -\pair{F_{\mathrm{out}}}{\mathcal U_\pm F_{\mathrm{in}}}\longrightarrow
                  \mp\ii\pair{F_{\mathrm{out}}^{(3)}}{H_{\mathrm{in}}}.
 \label{eq:surface}
\end{equation}
We extract the transition matrix from~(\ref{eq:surface}) as in Section~\ref{sec:currents}. We now return to unscaled momenta, so that $(D^{(3)})^2$ on an intermediate plane wave is the physical three-graviton energy $E_3$. For external plane waves, we denote the spatial overlap of the outgoing splitting current with the restored incoming tail by $\mathcal K_{FI}(\mathbf p',\mathbf p)$. Combining the two branches of the supercharge using the projectors $\Pi_{\pm,c}=(\one\pm q_c/\sqrt E)/2$, we obtain at leading order for $\ell\ge3$,
\begin{equation}
 \boxed{\mathbb T_{FI}(\mathbf p',\mathbf p)=q_F\mathcal K_{FI}(\mathbf p',\mathbf p)+\mathcal K_{FI}(\mathbf p',\mathbf p)q_I} ,
 \label{eq:effectiveT}
\end{equation}
where $q_I$ and $q_F$ are the free supercharges of the incoming and outgoing pairs. Equation~(\ref{eq:effectiveT}) is the effective counterpart of~(\ref{eq:transition}). It is the main result of our three-graviton description and the starting point for our calculation of graviton scattering by constituent exchange.

\subsection{From bound-state tails to light-cone perturbation theory}\label{sec:contact}
Continuing to assume free propagation of the three intermediate gravitons, we now evaluate the overlap $\mathcal K_{FI}$ in~(\ref{eq:effectiveT}). Our aim is to understand how the picture of graviton exchange emerges from an overlap of bound-state wave functions.

We first identify the three-graviton vertices in the momentum dependence of the bound-state tails. The incoming and outgoing tails describe the same three-graviton state of energy $E_3$. The excess over the external energy $E$ is the kinetic energy of the relative motion of $\mathrm A$ and $\mathrm B$ for the incoming tail, and of $\mathrm B$ and $\mathrm C$ for the outgoing tail. For either pair, with ranks $a,b$ and mass-weighted relative momentum $\boldsymbol{\xi}$, we thus have $|\boldsymbol{\xi}|^2/2=E_3-E$. We can write the Fourier transform~(\ref{eq:tail}) of the asymptotic bound-state wave function in terms of the splitting vertex of Section~\ref{sec:splitting} and the energy deficit,
\[
 -2g_{ab}Y(\widehat{\boldsymbol{\xi}})
 =\frac{g_{ab}\,\xi_m\xi_n|mn\rangle}{E-E_3} .
\]
The splitting vertex in the numerator is local because it is polynomial in the relative momentum. The coupling $g_{ab}$ encodes the short-distance binding dynamics.

We can also understand the locality of the interaction directly in position space. Let $\rho$ be the separation of $\mathrm B$ and $\mathrm C$ and $R\sim 1/p_0$ the distance of their center of mass from the spectator $\mathrm A$. Since the amplitude is independent of the cutoff, we can place the outgoing cutoff in Fig.~\ref{fig:missingtail}(b) at $\rho=\epsilon R$ with
\[
 1\ll\rho\ll R .
\]
Taking $p_0\to0$ first at fixed $\epsilon$ makes $\rho$ large enough to use the asymptotic bound-state wave function. Then taking $\epsilon\to0$ makes fusion local on the scale of the collision.

To evaluate the spatial overlap $\mathcal K_{FI}$ in~(\ref{eq:effectiveT}), we proceed as in Section~\ref{sec:currents} and associate a current with the asymptotic bound-state wave function. For each choice of spectator $j$, let $B_j$ multiply the external wavepacket by the bound-state tail of the other two gravitons, whose Fourier transform we displayed above, without imposing the cutoff $\chi_j$. Here $j=i$ labels the incoming spectator $\mathrm C$ and $j=f$ the outgoing spectator $\mathrm A$. We denote the free supercharges of the incoming and outgoing pairs in~(\ref{eq:effectiveT}) by $q_i=q_I$ and $q_f=q_F$, respectively. Following~(\ref{eq:source}), we define the current in the effective three-graviton description~by
\begin{equation}
 d_j=D^{(3)}B_j-B_jq_j .
 \label{eq:dipole}
\end{equation}
When $\mathrm B$ binds to $\mathrm C$, the outgoing current probes the incoming bound-state tail at the point of fusion. Indeed, the uncut tail obeys the free equation away from coincidence. Extending the asymptotic tail to coincidence gives rise to a singularity, with a corresponding current $d_f$ proportional to a derivative of a delta function (\hyperref[deriv:pair]{Appendix~\ref*{app:propagation}}).

Since the two cutoffs have disjoint support, $H_{\rm in}=B_i$ throughout the red band of Fig.~\ref{fig:missingtail}(b). To evaluate the flux across this band, we use~(\ref{eq:dipole}) and the fact that $\chi_f=1$ near the support of $d_f$. Thus
\[
 F_{\rm out}^{(3)}=[D^{(3)},\chi_f]B_f
 =D^{(3)}(\chi_f B_f)-\chi_f B_f q_f-d_f .
\]
In the overlap with $B_i$ we integrate the first term by parts, using $D^{(3)}B_i=B_i q_i+d_i$. The radial boundary terms vanish (Section~S1.5 of~\cite{companion}). The term with $d_i$ drops out since $\chi_f$ vanishes near its support. Between states of equal free supercharge eigenvalue the terms with $q_i$ and $q_f$ cancel, leaving
\[
 \mathcal K_{FI}=(F_{\rm out}^{(3)})^\dagger B_i=-d_f^\dagger B_i .
\]
We have thus expressed the overlap of two extended bound-state tails in terms of a local fusion interaction. To complete the identification with graviton exchange, we substitute this expression for $\mathcal K_{FI}$ into~(\ref{eq:effectiveT}). The incoming bound-state tail already supplies the splitting vertex and the graviton propagator. We now show that the action of the supercharges also reproduces the corresponding fusion vertex. Using~(\ref{eq:dipole}) and recalling that the external supercharges square to $E$ and the three-graviton supercharge to $E_3$, we find
\begin{equation}
 -q_f d_f^\dagger B_i-d_f^\dagger B_i q_i
 = B_f^\dagger(E-(D^{(3)})^2) B_i+d_f^\dagger d_i .
 \label{eq:deficit}
\end{equation}
Denoting the splitting vertices in the effective gravitational description by $V_j=\Delta E\,\widehat B_j$, we see that the energy deficit $\Delta E=E-E_3$ in the first term converts the outgoing bound-state tail into the corresponding fusion vertex $V_f^\dagger$. We thus recover the exchange amplitude of light-cone perturbation theory~\cite[Eq.~(3.28)]{bpp},
\begin{equation}
 \widehat B_f^\dagger\,\Delta E\,\widehat B_i
       = V_f^\dagger\,\frac{1}{E-E_3}\,V_i .
 \label{eq:exchangeprop}
\end{equation}
Remarkably, we obtain this result without postulating a cubic graviton interaction\footnote{Parvizi and Fatollahi~\cite[Eq.~(3.12)]{pf} anticipated this propagator. Qi~\cite[App.~E.5.1]{tail} obtained both terms in~(\ref{eq:deficit}) for elastic $(2,1)$ scattering.}.

The second term in~(\ref{eq:deficit}) is a contact interaction of order $p^2$ generated by constituent exchange. It is linear in $x$ in both polarization traces (\hyperref[deriv:contacttraces]{Appendix~\ref*{app:propagation}}) and thus drops out of the partial waves with $\ell\ge3$ used in Section~\ref{sec:ward}. The separation between exchange and contact interactions depends on the off-shell continuation of the three-graviton vertices. In Section~\ref{sec:singlegraviton} we use supersymmetry to determine the full contact interaction at this order for our choice of three-graviton vertices.

The same calculation applies to constituent exchange in elastic $(A,B)$ scattering with $A>B$. Recombination of the original daughters gives no contribution (Section~S1.5 of~\cite{companion}), and we recover the exchange of a graviton of rank $A-B$ (Table~\ref{tab:inputs} for $B=1$) with the same splitting amplitude as in inelastic scattering.

\subsection{Validity of the three-graviton approximation}\label{sec:common}
\looseness=-1 We now justify the replacement of the full Matrix theory dynamics by the three-graviton description in~(\ref{eq:surface}). We must establish that the splitting vertices are unaffected by the spectator or by the dressing of the scattering states, and that the three intermediate gravitons propagate freely to the required accuracy.

\paragraph{Spectator independence of the splitting amplitude.}
In Section~\ref{sec:ward} we used the same splitting amplitude $g_{ab}$ in scattering processes involving different spectators. We now justify this identification.

To extract the splitting amplitude, we must compare the wave function of a graviton splitting in the presence of a spectator with that of three widely separated gravitons. For two blocks we use the gauge transformations mixing them to impose the transverse gauge condition $\sum_i z_i W_i=0$, where $z$ is the mass-weighted separation of their centers and $W_i$ are the off-diagonal matrices of Section~\ref{sec:splitting} \cite[following Eq.~(2.2)]{ly}, \cite[Eq.~(A.1)]{pieces}. For three blocks there are two ways to impose this condition. We can fix the gauge in two stages, first separating the parent graviton $\mathrm{(A+B)}$ from the spectator $\mathrm C$, and then separating $\mathrm A$ from $\mathrm B$. Alternatively, we can fix the gauge for all three gravitons at once\footnote{\rule{0pt}{\dimexpr\footnotesep+4pt\relax}Qi compared the wave functions \cite[Eq.~(A.24)]{pieces} and matched the currents at rank three \cite[App.~D.1]{tail}.}. In the first gauge, fluctuations of the strings connecting $\mathrm C$ to either daughter are transverse to the line joining $\mathrm C$ to the center of mass $P$ of $\mathrm{(A+B)}$. In the second gauge, they are transverse to the respective sides $\mathrm{AC}$ and $\mathrm{BC}$ of the triangle. The angles between these directions remain fixed as we scale up the triangle, so the difference between the two gauge choices persists even at arbitrarily large separations.

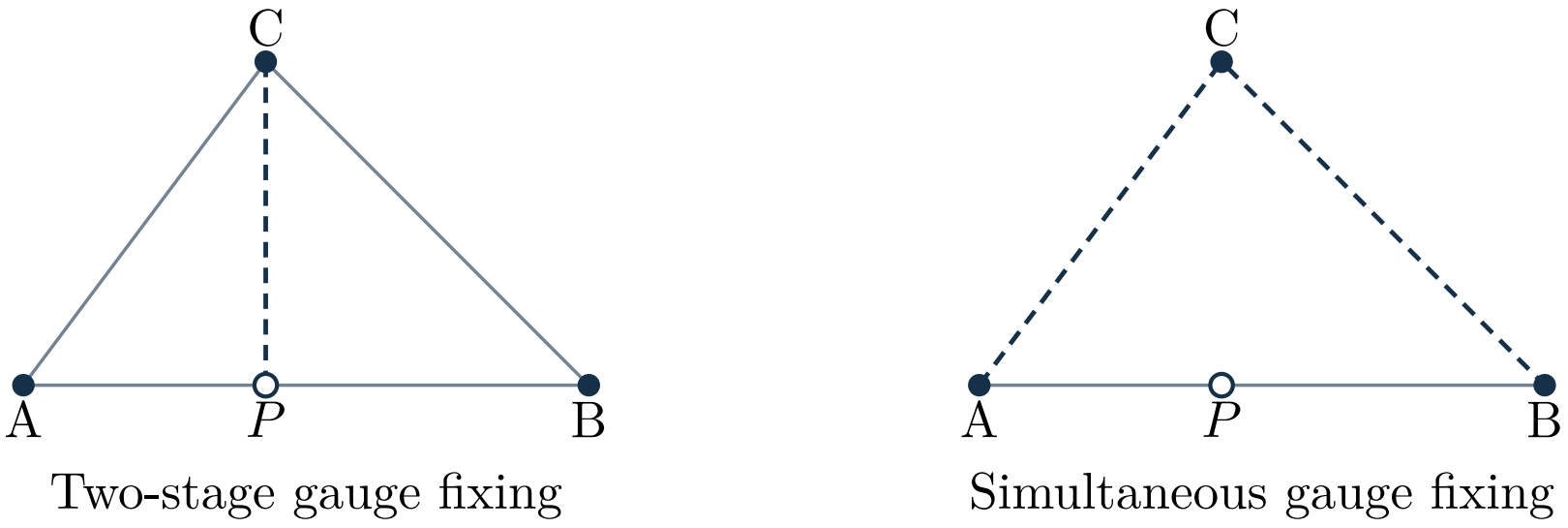
\begingroup
\par\smallskip\noindent
\begin{minipage}{\linewidth}
\centering
\begin{tikzpicture}[scale=.92,font=\small,
  side/.style={draw=ink!60,line width=.65pt},
  axis/.style={draw=ink,line width=.9pt,dash pattern=on 3pt off 2pt},
  point/.style={circle,fill=ink,inner sep=1.55pt}]
\foreach \panel/\shiftx in {1/0,2/7.1}{
  \begin{scope}[xshift=\shiftx cm]
    \coordinate (A) at (-1.8,0);
    \coordinate (B) at (2.4,0);
    \coordinate (C) at (0,2.4);
    \coordinate (P) at (0,0);
    \draw[side] (A)--(B);
    \ifnum\panel=1
      \draw[side] (A)--(C)--(B);
      \draw[axis] (C)--(P);
      \node at (.3,-.82) {Two-stage gauge fixing};
    \else
      \draw[axis] (A)--(C)--(B);
      \node at (.3,-.82) {Simultaneous gauge fixing};
    \fi
    \foreach \v/\pos in {A/below,B/below,C/above}{
      \node[point] at (\v) {};
      \node[\pos,inner sep=3pt] at (\v) {$\mathrm{\v}$};
    }
    \node[point,fill=white,draw=ink,line width=.8pt] at (P) {};
    \node[below,inner sep=3pt] at (P) {$P$};
  \end{scope}
}
\end{tikzpicture}
\end{minipage}\par\smallskip
\endgroup

\begin{samepage}
In the first description, the splitting amplitude $g_{ab}$ is a property of the parent graviton alone. We must show that the passage to the second description introduces no spectator-dependent factor. At leading order, the two descriptions differ only in their representation of the ground state of the strings connecting the three gravitons.
\par\end{samepage}

The two gauge choices provide different coordinates on the same physical configuration space. At leading order in the large separation expansion, they describe the same quadratic Hamiltonian for the connecting strings (Section~S4.2 of~\cite{companion}). Since the change of representation is unitary and the oscillator ground state is unique, the two normalized ground states must agree up to a phase.

\enlargethispage{1.25\baselineskip}
We next compare the phases of the fermionic ground states. At fixed internal size and large separation, we can perform this comparison for commuting matrices. As we show in Sections~S1.1 and S4.2 of~\cite{companion}, neither reordering the occupied fermion modes nor reversing the orientation of a string introduces a relative sign. Since the internal wave functions are normalizable, configurations with very large internal radii carry arbitrarily little probability. We can thus remove the restriction to fixed internal sizes when comparing the wave functions. Using the asymptotic form of the bound-state wave functions discussed in Sections~\ref{sec:splitting} and~\ref{sec:estimates}, we conclude that the spectator changes neither the magnitude nor the phase of the coefficient of the bound-state tail. We must still establish that the same coefficient enters the scattering current.

\paragraph{Free motion of the three centers.}
We next justify our assumption that the three gravitons propagate freely between splitting and fusion. As the gravitons move, the ground state of the strings connecting them changes, potentially giving rise to an effective interaction. Indeed, at separations of order $1/p_0$, this effect gives an order-one correction to the rescaled supercharge $D/p_0$. However, as we show in Section~S1.3 of~\cite{companion}, the projection of this correction onto the string ground state vanishes. The remaining correction involves excited strings and, as in Section~\ref{sec:dressing}, their large excitation gap allows us to absorb it into a dressing of the scattering state. We thus recover the free supercharge $D^{(3)}$ at leading order within the three-graviton sector. We must still examine whether transitions to states with more gravitons modify the leading amplitude.

\paragraph{The physical splitting amplitude.}
We have shown that the coefficient of the bound-state tail is independent of the spectator. The scattering amplitude, however, involves the physical current $F_c=\LL\Psi_c$, where $\LL=D/p_0-\ii\partial_\tau$. As we saw in Section~\ref{sec:estimates}, the string supercharge grows as $\sqrt R$, so a small difference $Z_c$ between the BFSS wave function and its three-graviton approximation can produce a parametrically large current $\LL Z_c$.

As in Section~\ref{sec:dressing}, we use the large excitation gap of the connecting strings to dress the three-graviton wave. In the overlap with $\LL Z_c$, we integrate by parts to transfer $\LL$ to the dressed wave. Its current has bounded time-integrated norm, so the overlap vanishes with $Z_c$ as $p_0\to0$. Furthermore, the effect of $\LL Z_c$ does not accumulate over the duration of the collision. Since the same supercharge determines the current and its propagation, the integrand of (\ref{eq:retarded}) for the current $\LL Z_c$ is a total derivative,
\[
 e^{-\ii D(\tau-\tau')/p_0}(\LL Z_c)(\tau')
 =-\ii\frac{\partial}{\partial\tau'}
 \left[e^{-\ii D(\tau-\tau')/p_0}Z_c(\tau')\right].
\]
With a smooth cutoff in time the initial boundary term vanishes (Section~S1.5 of~\cite{companion}), leaving only the contribution at the observation time $\tau'=\tau$,
\begin{equation}
 \mathcal U_\pm\LL Z_c=\mp\ii Z_c .
 \label{eq:graphZ}
\end{equation}
Propagating $\LL Z_c$ thus reproduces the small difference $Z_c$ up to a phase.

Since the overlap of the dressed three-graviton wave with $F_c$ is linear in the scattering current, it determines the phase of the splitting amplitude as well as its magnitude. We conclude that the coupling governing graviton splitting in the scattering amplitude is precisely $g_{ab}$, including its phase, as determined from the asymptotic bound-state wave function in Section~\ref{sec:splitting}.

\paragraph{Time evolution of the three-graviton state.}
Configurations in which both scattering gravitons split simultaneously are subleading. Indeed, the bound-state tail falls off as $R^{-9}$, so integrating its squared magnitude over daughter separations of order $R$ in nine dimensions gives a probability of order $R^{-9}$. A simultaneous splitting incurs this suppression twice. At each vertex we thus need only consider two daughters and a spectator.

Between splitting and fusion, however, any intermediate graviton of rank greater than one can itself split at arbitrarily low energy. Even a weak coupling to states with four or more gravitons could matter over the long duration of a low-energy collision. To estimate the combined effect of all such intermediate states, we need not calculate their individual contributions. Instead, we substitute the freely propagating three-graviton wave, dressed as in Section~\ref{sec:dressing}, into the full BFSS equations of motion. The resulting error acts as a current generating the correction to free propagation. Having accounted for the contribution of $\LL Z_c$ in~(\ref{eq:graphZ}), we need only estimate the effect of the remaining current. Since time evolution preserves norms, the norm of the correction it generates is bounded by the integral of the norm of this current over the duration of the collision.

Recall from Section~\ref{sec:scales} that for $\ell\ge3$ the centrifugal barrier suppresses short distances and the falloff of the bound-state tails suppresses large distances. The collision thus takes place at separations of order $1/p_0$ and lasts a time of order one in rescaled units. By the free-motion argument above, the error in the free evolution of a smooth dressed three-graviton wave at these separations vanishes as $p_0\to0$.\enlargethispage{1\baselineskip} Using~(\ref{eq:outer}) and~(\ref{eq:shell}), we show in Section~S1.5 of~\cite{companion} that the time integral of the norm of this error tends to zero, while the corresponding integral for the outgoing current stays bounded. The excited strings require separate consideration. Although their contribution to the current can be of leading order, their large excitation energy suppresses their propagation (Section~S2.7 of~\cite{companion}). The overlap of the correction with the outgoing current therefore vanishes. Thus, although additional gravitons can be produced and recombine at arbitrarily low energy, the leading inelastic amplitude for $\ell\ge3$ is given by constituent exchange, with three gravitons propagating freely between splitting and fusion.

\section{The four-graviton amplitude at finite \texorpdfstring{$N$}{N}}\label{sec:amplitude}
In this section we calculate the four-graviton amplitude for arbitrary longitudinal momentum transfer, including elastic scattering. We check the resulting quadrupole by isolating the single graviton in the $s$ channel and compare the amplitude with eleven-dimensional supergravity. Finally we discuss which aspects of this agreement constitute a dynamical test of Matrix theory.

\subsection{Graviton scattering with arbitrary longitudinal momentum transfer}\label{sec:distribution}
Using the splitting amplitudes determined in Section~\ref{sec:ward} and the effective three-graviton description of Section~\ref{sec:propagator}, we can now calculate constituent exchange by ordinary second-order perturbation theory.

Consider first the inelastic reaction $(a,b)\to(a',b')$, with $a>a'\ge b'>b$. In both exchanges of Fig.~\ref{fig:routes}(a,b) the rank-$a$ graviton splits, three gravitons propagate freely and one daughter fuses with the rank-$b$ graviton. For the $t$ channel the intermediate ranks are $(a',k_1,b)$, where $k_1=a-a'$. Using the normalization of Section~\ref{sec:splitting}, we write the exchange contribution~(\ref{eq:exchangeprop}) to the transition matrix~(\ref{eq:effectiveT}) as
\[
 V_f^\dagger\frac{1}{E-E_3}V_i,\qquad
 V_i=\widehat g_{a',k_1}\,\xi_{i,m}\xi_{i,n}|mn\rangle,\qquad
 V_f=\widehat g_{k_1,b}\,\xi_{f,m}\xi_{f,n}|mn\rangle .
\]
Here $\boldsymbol{\xi}_i$ and $\boldsymbol{\xi}_f$ are the relative momenta of the daughters and of the fusing pair, respectively. For the $u$ channel we interchange the outgoing gravitons, transferring $k_2=a-b'$ units instead. Using~(\ref{eq:coupling}) and the kinematic factors $r_\alpha,d_\alpha,h_\alpha$ of Section~\ref{sec:exchange}, we have
\[
 \widehat g_{ab}=2\pi^2(a+b)^{1/4}(ab)^{3/4},\qquad
 \frac{1}{E-E_3}=-\frac{2d_\alpha^2}{p^2 h_\alpha},\qquad
 h_\alpha=1+r_\alpha^2-2r_\alpha x .
\]

To determine the scalar amplitude $T_{FI}$ we take the trace and supertrace, since supersymmetry then gives the full amplitude $U(\mathbf n',\mathbf n)T_{FI}$ (Section~\ref{sec:pol}). Summing over intermediate polarizations as in Section~\ref{sec:exchangeangles} and including the Jacobian $d_\alpha^{-9}$ and external state normalization gives $p^2\sum_\alpha U_\alpha X_{r_\alpha}^\pm/\sqrt{\nu_I\nu_F}$, with $U_\alpha$ and $X_{r_\alpha}^\pm$ given by~(\ref{eq:products}) and~(\ref{eq:X}). By Sections~\ref{sec:scales} and~\ref{sec:common}, these exchanges exhaust both traces at order $p^2$ for $\ell\ge3$. Each contributes a pole term proportional to $W(\pm x)$ and a cubic polynomial in $x$~(\ref{eq:cubic}). The relative weights fixed by supersymmetry in~(\ref{eq:interference}) ensure that the cubic terms cancel. The remaining quadratic polynomial drops out for $\ell\ge3$. Comparing the pole terms with~(\ref{eq:characters}), we see that the calculated partial waves of both traces are reproduced by the scalar amplitude
\begin{equation}
 T_{FI}=-\frac{p^2}{2\sqrt{\nu_I\nu_F}}\sum_{\alpha=1,2}
                  \frac{r_\alpha^2 U_\alpha}{d_\alpha^3 h_\alpha}+\cdots .
 \label{eq:poles}
\end{equation}
\begingroup\linespread{1.0}\selectfont
\setlength{\abovedisplayskip}{5pt plus 1pt minus 2pt}
\setlength{\belowdisplayskip}{5pt plus 1pt minus 2pt}
\setlength{\belowdisplayshortskip}{4pt plus 1pt minus 1pt}
Already at finite $N$, the transverse and discrete longitudinal momenta combine to give the ten-dimensional scattering angle. Writing $Z=\Omega\cdot\Omega'$ for its cosine, we find
\[
 1-Z=\frac{2ab'}{N^2}h_1,\qquad
 1+Z=\frac{2aa'}{N^2}h_2.
\]
Substituting the splitting amplitudes~(\ref{eq:coupling}) into~(\ref{eq:poles}), we obtain
\[
 T_{FI}=-\frac{4\pi^4 p^2(\mu_I\mu_F)^{7/4}}{\sqrt{\nu_I\nu_F}}
 \biggl(\underbrace{\frac{1}{1-Z}}_{t\text{ channel}}
       +\underbrace{\frac{1}{1+Z}}_{u\text{ channel}}\biggr)+\cdots .
\]
Although the $t$- and $u$-channel exchanges generally transfer different longitudinal momenta, the two poles have equal coefficients, as required by gravitational crossing symmetry. This follows from the supersymmetry Ward identity~(\ref{eq:interference}) of Section~\ref{sec:recursion}. Adding the two contributions gives the result~(\ref{eq:answer}),
\begin{equation}
 \boxed{\begin{aligned}
 \widetilde{\mathbb T}_{FI}&=U(\mathbf n',\mathbf n)\,T_{FI},\\[3pt]
 T_{FI}&=-\frac{8\pi^4 p^2(\mu_I\mu_F)^{7/4}}
 {\sqrt{\nu_I\nu_F}\,(1-Z^2)}+\cdots.
 \end{aligned}}
 \label{eq:mainamplitude}
\end{equation}

Here $p^2=s/N$ is the square of the mass-weighted relative transverse momentum. We denote the incoming and outgoing reduced masses by $\mu_I,\mu_F$ and the corresponding identical-particle normalization factors by $\nu_I,\nu_F$. The ellipsis denotes corrections subleading in $p$ for smooth wavepackets at fixed rank.

It remains to show that~(\ref{eq:mainamplitude}) gives the complete inelastic amplitude at order $p^2$. Any additional contribution that leaves the calculated partial waves with $\ell\ge3$ unchanged can modify the trace and supertrace only by polynomials $q_1(x)$ and $q_2(x)$ of degree at most two in the cosine $x$ of the transverse scattering angle. The Ward identity~(\ref{eq:ward}) requires $(1-x)^4q_1(x)=(1+x)^4q_2(x)$. Thus $q_1$ must have a fourth-order zero at $x=-1$ and $q_2$ at $x=1$, which is possible only if both vanish identically. Supersymmetry therefore determines the \emph{net} contribution of the lower partial waves, including contributions from intermediate states that we have not calculated explicitly. In particular, the contribution of the single-graviton intermediate state in the $s$ channel is already encoded in~(\ref{eq:mainamplitude}), as we verify in Section~\ref{sec:singlegraviton}.

We now show that~(\ref{eq:mainamplitude}) also holds for elastic scattering. The gravitons interact through the long-range $v^4/r^7$ force and, for unequal ranks, also through constituent exchange. The two contributions give the $1/(1-Z)$ and $1/(1+Z)$ poles, respectively. For identical gravitons both poles arise from the long-range interaction, with the two possible assignments of the outgoing momenta. Using the splitting amplitudes~(\ref{eq:coupling}), we find that the two poles have equal coefficients, precisely as in~(\ref{eq:mainamplitude}).

In Section~\ref{sec:elastic} we isolated the long-range interaction by eliminating terms constant or linear in the incident energy at fixed transverse momentum transfer. To determine the full elastic amplitude we must now recover these terms. After separating the rank-$N$ bound state, we apply the argument of Section~\ref{sec:dressing} to the entire rank-$N$ system. We find that the coupling of the scattering current to the low-energy continuum is sufficiently weak that the supersymmetry Ward identity fixes the full leading elastic amplitude. We outline the argument in \hyperref[deriv:elasticlimit]{Appendix~\ref*{app:osc}}. We thus obtain~(\ref{eq:mainamplitude}) with $F=I$.
\endgroup

\subsection{The emergence of crossing symmetry}\label{sec:singlegraviton}
\begingroup\linespread{1.0}\selectfont
\setlength{\abovedisplayskip}{5pt plus 1pt minus 2pt}
\setlength{\belowdisplayskip}{5pt plus 1pt minus 2pt}
\setlength{\belowdisplayshortskip}{4pt plus 1pt minus 1pt}
In Section~\ref{sec:distribution} we used supersymmetry to reconstruct the complete inelastic amplitude from the partial waves with $\ell\geq3$. The $\ell=2$ partial wave, or quadrupole, provides a particularly interesting check of this reconstruction since it receives contributions from all three exchange channels of Fig.~\ref{fig:routes}. We first extract the $s$-channel contribution from~(\ref{eq:mainamplitude}). We then test this prediction directly in Matrix theory by separating the rank-$N$ bound state from the continuum in~(\ref{eq:transition}).

\paragraph{The quadrupole from supersymmetry.}
Only the $t$- and $u$-channel poles are explicit in the scalar amplitude~(\ref{eq:mainamplitude}). However, the polarization factor $U(\mathbf n',\mathbf n)$ has a nontrivial angular dependence. Multiplying by this factor mixes partial waves and, as we now show, reconstructs the $s$-channel quadrupole.

Recall that $U$ implements the rotation $\gamma(\mathbf n')\gamma(\mathbf n)$ of Section~\ref{sec:pol}. On a vector this acts by two successive reflections. Writing $w=\mathbf p'\cdot\mathbf p$, we obtain
\[
 \mathsf R=\one-\frac{2}{p^2}
 (\mathbf p\mathbf p^{\mathsf T}+\mathbf p'\mathbf p'^{\mathsf T})
 +\frac{4w}{p^4}\mathbf p'\mathbf p^{\mathsf T}.
\]
On a graviton the last term can act on both tensor indices, giving a factor of $1/p^8$. On the three-form this contribution vanishes by antisymmetry, while on the gravitino the spinor rotation supplies only one further factor of $1/p^2$. Thus only the $\mathbf{44}$ of relative polarization states can contribute to the single-particle pole, precisely the representation entering the bound-state tail. We use the notation
\[
 Y(\mathbf n)=\left(n_i n_j-\frac{\delta_{ij}}9\right)|ij\rangle,\qquad
 g_I=g_{ab},\qquad g_F=g_{a'b'} .
\]

With $q,q'$ the incoming and outgoing longitudinal direction cosines, we have $Z=qq'+\beta w/p^2$, where $\beta=4\sqrt{\mu_I\mu_F}/N$. The scalar factor in~(\ref{eq:mainamplitude}) supplies six powers of $p$ in the numerator,
\[
 \frac{p^2}{1-Z^2}=\frac{p^6}{p^4-(qq'p^2+\beta w)^2}.
\]
To isolate the pole we treat $w$ and $p^2$ as independent variables in this rational function. With $Y(\mathbf p)=p_i p_j|ij\rangle=p^2Y(\mathbf n)$, the term with a $1/p^2$ denominator is
\[
 \frac{8\pi^4(\mu_I\mu_F)^{7/4}}{\sqrt{\nu_I\nu_F}}\,
 \frac{16}{\beta^2p^2}
 |Y(\mathbf p')\rangle\langle Y(\mathbf p)|
 =\frac{g_Fg_I^*}{E}|Y(\mathbf p')\rangle\langle Y(\mathbf p)| ,
\]
where we used~(\ref{eq:labels}) and~(\ref{eq:coupling}). Here $E=p^2/2$ is the energy of the incident pair measured from the one-graviton threshold. For real momenta $w=p^2 x$ and the whole expression is of order $p^2$.

\begin{samepage}
In \hyperref[deriv:locality]{Appendix~\ref*{app:propagation}} we show that subtracting all three exchanges removes all the poles of~(\ref{eq:mainamplitude}), leaving a local contact interaction quadratic in the momenta. To order $p^2$,
\[
 \boxed{\displaystyle
 \widetilde{\mathbb T}_{FI}
 =\underbrace{\frac{V_F V_I^\dagger}{E}}_{s\text{ channel}}
 +\frac{1}{\sqrt{\nu_I\nu_F}}\left(
   \underbrace{\frac{d_1^{-9}V_{f1}^\dagger V_{i1}}{E-E_{3,1}}}_{t\text{ channel}}
  +\underbrace{\frac{d_2^{-9}V_{f2}^\dagger V_{i2}}{E-E_{3,2}}}_{u\text{ channel}}
 \right)+\widetilde{\mathbb T}_{\rm contact}.}
\]
\end{samepage}
Here $V_I=g_Ip^2|Y(\mathbf n)\rangle$ and $V_F=g_Fp^2|Y(\mathbf n')\rangle$, with the identical-particle factors already included in $g_I,g_F$ (Section~\ref{sec:splitting}). The $t$- and $u$-channel terms use the conventions of Section~\ref{sec:distribution}. The contact interaction depends on our choice of conventions for the off-shell continuation of the three-graviton vertices (Section~\ref{sec:contact}). A quadratic contact interaction cannot contribute to the $\ell=2$ partial wave in both the initial and final states. The quadrupole is therefore independent of this choice.

\paragraph{The quadrupole directly from Matrix theory.}
With the center of mass removed, the normalized rank-$N$ bound state $b_N$ has zero energy and is annihilated by the BFSS supercharge $D$. Since it is orthogonal to the continuum even in the absence of a gap, we can use $P_N=|b_N\rangle\langle b_N|$ to isolate its contribution to the propagator in~(\ref{eq:transition}) on either branch $q=\pm\sqrt E$,
\[
 \frac{1}{\sqrt E\mp D+\ii0}
 =\frac{P_N}{\sqrt E+\ii0}
 +\frac{1-P_N}{\sqrt E\mp D+\ii0}.
\]
Bajaj and Lin~\cite[Eq.~(2.18)]{bl} isolated this pole for two D0-branes.

The first term describes $s$-channel exchange. For real on-shell momenta this exchange is nonsingular at threshold but still contributes at order $p^2$. Each vertex in Fig.~\ref{fig:routes}(c) supplies a factor of $p^2$, while the rank-$N$ graviton propagator gives $1/E=2/p^2$. Here the daughters at the splitting and fusion vertices of Section~\ref{sec:splitting} are the external gravitons themselves, so the quadrupole at each vertex contributes directly to the $\ell=2$ partial wave.

\begin{samepage}
Projecting the current $\mathcal F_c=D J_c-J_c q_c$ gives $P_N\mathcal F_c=-P_N J_c q_c$ for $c=I,F$. Substituting into~(\ref{eq:transition}) and summing over both signs of the supercharge, we obtain the bound-state contribution $\widetilde{\mathbb T}_s$ to the transition matrix,
\[
 \widetilde{\mathbb T}_{s} = E C_{FI}+q_F C_{FI}q_I,\qquad C_{FI}=J_F^\dagger P_N J_I .
\]
\end{samepage}

At small momentum the tail of $b_N$ determines the quadrupole of the overlap $J_c^\dagger b_N$ with the asymptotic states~(\ref{eq:channelmap}). By~(\ref{eq:tail}) this is $-2g_c Y(\mathbf n)$ for momentum direction $\mathbf n$.

Our use of the asymptotic tail for $\ell=2$ may seem at odds with Section~\ref{sec:scales}, where we could neglect short-distance contributions only for $\ell\ge3$. The difference is that projecting onto the bound state eliminates the action of the interacting supercharge, since $D b_N=0$. The free supercharge can lower the angular momentum by at most one, so even for $\ell=2$ the centrifugal barrier still suppresses short-distance contributions.

Since $Y$ is even and $q_c$ is odd in the momentum, the term $q_F C_{FI}q_I$ drops out of the quadrupole. We thus obtain
\[
 \left.\widetilde{\mathbb T}_{s}\right|_{2\leftarrow2}
 =\frac{g_F g_I^*p^4}{E}|Y(\mathbf n')\rangle\langle Y(\mathbf n)|
 \quad\text{to leading order}.
\]
This reproduces the $s$-channel quadrupole predicted by~(\ref{eq:mainamplitude}) with the correct normalization for every polarization.

\begin{samepage}
We turn next to the continuum contribution, obtained by inserting $1-P_N$ in the propagator in~(\ref{eq:transition}). Recall that for $\ell=2$ the centrifugal barrier alone was insufficient to suppress scattering at short distances (Section~\ref{sec:scales}). Once we project out the rank-$N$ graviton, a current localized at separation $R$ couples sufficiently weakly to the low-energy continuum that acting on it with the inverse supercharge enhances its norm by at most a factor of order $R$. Compared with the incident wavelength $1/p_0$, this gives an extra suppression by $p_0R$ at short distances (\hyperref[deriv:quadrupole]{Appendix~\ref*{app:propagation}}). We can therefore use the three-graviton description of Section~\ref{sec:propagator} even for $\ell=2$ on both external legs. The continuum gives precisely the $t$- and $u$-channel exchanges at order $p^2$. Adding the bound-state contribution, we find agreement with~(\ref{eq:mainamplitude}) for the entire inelastic quadrupole.\par
\end{samepage}

\enlargethispage{1.5\baselineskip}
Thus, even for the quadrupole, where the centrifugal barrier alone provides no suppression of short distances, the leading scattering amplitude is determined entirely by the asymptotic tails of the bound-state wave functions.

We recover the crossing symmetry of the leading gravitational amplitude at the discrete longitudinal momenta allowed at finite $N$. The same three-graviton vertex governs all three channels, even though a single bound graviton propagates in the $s$ channel and three gravitons propagate in the $t$ and $u$ channels. Moreover, once we choose the off-shell continuation of the vertices, supersymmetry fixes the remaining contact interaction, leaving no independent coupling at this order.\par
\endgroup

\subsection{Agreement with eleven-dimensional supergravity}\label{sec:gravity}
We start by calculating the four-graviton tree amplitude in eleven-dimensional supergravity at the same discrete longitudinal momenta as in~(\ref{eq:mainamplitude}). To extract the scalar amplitude defined in Section~\ref{sec:pol}, we choose identical circular graviton polarizations perpendicular to the scattering plane. Since the polarization rotation $U(\mathbf n',\mathbf n)$ acts in the scattering plane, it leaves these polarizations unchanged. The polarization factor thus has unit matrix element, so the scattering amplitude coincides with the scalar amplitude. With the sign convention of Section~\ref{sec:spin} and the standard relativistic normalization of external states, the scalar amplitude of eleven-dimensional supergravity~\cite{gmpv,bern} is
\begin{equation}
 \mathcal M=-8\pi G_{11}\frac{s^4}{stu}.
 \label{eq:einsteintree}
\end{equation}

Here $G_{11}$ is the eleven-dimensional Newton constant and $s=Np^2$, $t=-s(1-Z)/2$ and $u=-s(1+Z)/2$, where $Z$ is the cosine of the ten-dimensional scattering angle. After factoring out the kinematic numerator $s^4$, the crossing symmetry of $1/(stu)$ is manifest.

To compare $\mathcal M$ with $T_{FI}$, we must convert to the normalization of external states used in Matrix theory. On a null circle of circumference $L_-=2\pi$, each external graviton of rank $m$ contributes a factor $(2mL_-)^{-1/2}$ and the longitudinal integral gives $L_-$. Changing from physical transverse momentum to the mass-weighted relative momentum introduces a further factor $\mu^{9/4}$ for each pair. Including the identical-particle factors of Section~\ref{sec:spin}, we obtain
\begin{equation}
 T^{\rm tree}_{FI}=\frac{(\mu_I\mu_F)^{9/4}}
 {4L_-\sqrt{ab a' b'\,\nu_I\nu_F}}\mathcal M .
 \label{eq:treeconversion}
\end{equation}
Using $G_{11}=2\pi^4$ in our units~\cite[App.~C]{msy}, we recover the expression~(\ref{eq:mainamplitude}) for both elastic and inelastic scattering in Matrix theory, including its absolute normalization at every finite $N$.

In inelastic scattering we can also compare the energy denominators obtained in Sections~\ref{sec:contact} and~\ref{sec:singlegraviton} with the covariant graviton propagators of eleven-dimensional supergravity. Each intermediate graviton is on shell, but light-cone energy need not be conserved at each vertex. The effective three-graviton vertices of Section~\ref{sec:contact} can therefore be nonzero even for real momenta. Using the kinematics of Section~\ref{sec:exchange}, we find that the energy deficits in the three channels satisfy
\[
 2k_1\Delta E_1=t,\qquad 2k_2\Delta E_2=u,\qquad 2NE=s.
\]
Thus the different intermediate states in Matrix theory shown in Fig.~\ref{fig:routes} reproduce the three graviton propagators of supergravity. A direct comparison of the individual three-graviton vertices would require specifying a common convention for their off-shell continuation.

We now examine how much of this agreement with supergravity follows from supersymmetry and factorization alone. Supersymmetry fixes the polarization dependence of the amplitude, while factorization fixes the residues of the $t$- and $u$-channel graviton poles in terms of the splitting amplitudes~(\ref{eq:coupling}). These constraints alone still allow an inelastic amplitude of the form
\[
 \widetilde{\mathbb T}_{FI}
 =p^2 U(\mathbf n',\mathbf n)\left[
 -\frac{8\pi^4(\mu_I\mu_F)^{7/4}}{\sqrt{\nu_I\nu_F}\,(1-Z^2)}
 +f_{FI}(x)\right]+\cdots,
\]
where $f_{FI}(x)$ is an arbitrary function of the transverse scattering angle, regular at both poles and subject to particle exchange symmetry. Both poles lie outside the physical region for inelastic scattering, since forward and backward scattering would preserve the unordered pair of ranks.

Our result~(\ref{eq:mainamplitude}) gives $f_{FI}(x)=0$ for every allowed change of partition. A generic nonzero $f_{FI}(x)$ would spoil both the agreement with tree-level supergravity and gravitational crossing symmetry. A separate dependence on the longitudinal momentum fractions surviving at large $N$ would also spoil full rotational invariance.

As we saw in Section~\ref{sec:distribution}, supersymmetry requires any such correction to change at least one partial wave with $\ell\geq3$ in the trace or supertrace. However, in either trace a contribution analytic in the momenta can contain only the $\ell=0,1$ partial waves at order $p^2$, since the only angle-dependent quadratic invariant is $\mathbf p\cdot\mathbf p'=p^2x$. A nonzero $f_{FI}(x)$ would therefore signal a nonlocal contribution to the effective interaction between gravitons. Indeed, in eleven-dimensional gravity with maximal supersymmetry, the first independent local correction to the four-graviton amplitude comes from the $R^4$ interaction~\cite[eqs.~(1)--(2)]{gmpv}, at order $p^8$. In Matrix theory the continuum extends down to zero energy, so we cannot assume analyticity at threshold. Here the dynamical analysis of Sections~\ref{sec:physical} and~\ref{sec:propagator} is essential. In inelastic scattering we have shown that constituent exchange exhausts the higher partial waves at order $p^2$. Thus, despite the gapless continuum, we recover the expected local gravitational description at leading order.

\section{Full rotational invariance at large \texorpdfstring{$N$}{N}}\label{sec:rotations}
We now express the complete leading amplitude~(\ref{eq:mainamplitude}) between normalized wavepackets in manifestly $SO(10)$-invariant form. In the eleven-dimensional center-of-mass frame the incoming spatial momenta are $\pm(\sqrt{s}/2)\Omega$ and the outgoing ones $\pm(\sqrt{s}/2)\Omega'$. As in Section~\ref{sec:spin}, the ten-dimensional unit vector $\Omega$ combines the nine-dimensional transverse direction $\mathbf n$ with the longitudinal direction cosine $q$,
\[
 \Omega=(\sqrt{1-q^2}\,\mathbf n,q),\qquad q=2a/N-1,
\]
and similarly for $\Omega'$. The poles already depend only on $Z=\Omega'\cdot\Omega$. It remains to see how the rank dependence supplies the rotationally invariant angular measure and how $U(\mathbf n',\mathbf n)$ accounts for the rotation of the polarizations.

\paragraph{Wavepacket normalization.}
At fixed energy we denote the angular wave function of a graviton pair of ranks $(a,N-a)$ by $\psi_a(\mathbf n)$, suppressing the polarization indices. For unequal ranks we include both orderings of the pair, each with a factor $1/\sqrt2$ to preserve the norm. For equal ranks the factor $1/\sqrt2$ is already present in~(\ref{eq:mainamplitude}) since $\nu=2$. The incoming and outgoing pairs thus give a combined factor of $1/2$.

The allowed values of $q$ are uniformly spaced by $\Delta q=2/N$. To replace the sum over ranks by an integral over $q$ while preserving the norm, we write
\[
 \psi_a(\mathbf n)=\sqrt{\Delta q}\,\psi(q,\mathbf n),\qquad
 \sum_{a=1}^{N-1}\|\psi_a\|^2
 \ \longrightarrow\ \int_{-1}^{1}\dd q\,\|\psi(q,\cdot)\|^2 .
\]
Here the norm includes the sum over polarizations and the integral over $\mathbf n$ with the normalized transverse measure $\dd\Omega_8/|\sph^8|$.

\paragraph{The rotationally invariant angular measure.}
In ten spatial dimensions the angular measure is $\dd\Omega_9=w(q)\,\dd q\,\dd\Omega_8$ with $w(q)=(1-q^2)^{7/2}$. Thus a wavepacket $f(\Omega)$ normalized with respect to $\dd\Omega_9/|\sph^8|$ corresponds to $\psi(q,\mathbf n)=\sqrt{w(q)}\,f(\Omega)$. The reduced masses in~(\ref{eq:mainamplitude}) supply a second square root of this weight for each pair, since $\mu_I^{7/4}=(N/4)^{7/4}\sqrt{w(q)}$ and similarly for $\mu_F$.

Phase space in nine transverse dimensions supplies $p^7/(2\pi)^8$ (Section~\ref{sec:spin}), giving $p^9=(s/N)^{9/2}$ together with the $p^2$ in~(\ref{eq:mainamplitude}). Combining these factors with the wavepacket normalization and using $|\sph^8|=32\pi^4/105$, we obtain the coefficient of $\ii s^{9/2}$ apart from the angular and polarization factors,
\[
 \frac{8\pi^4|\sph^8|}{(2\pi)^8}\,\frac12\,
 \frac{(N/4)^{7/2}}{N^{9/2}}
 =\frac{1}{26880N}=\frac{\Delta q}{53760}.
\]
In~(\ref{eq:grid}) and~(\ref{eq:polarizedlimit}) we take the low-energy limit of the rescaled kernel against smooth wavepackets, as in Section~\ref{sec:spin}.
Suppressing the identity on the center-of-mass polarizations, we obtain~\cite[Sec.~S5.1]{companion}
\begin{equation}
 \lim_{s\to0^+}\frac{(S-\one)_{FI}(\mathbf n',\mathbf n)}{\ii s^{9/2}}
 =\frac{\Delta q\,\sqrt{w(q)w(q')}}{53760}\,
 \frac{U(\mathbf n',\mathbf n)}{1-Z^2}
  .
 \label{eq:grid}
\end{equation}
Equation~(\ref{eq:grid}) includes elastic scattering, $q'=\pm q$. For each incoming rank there are at most two such entries, each proportional to $\Delta q$. Since the forward and backward singularities are integrable even over the transverse directions alone, their combined contribution vanishes as $1/N$ (Section~S5.1 of~\cite{companion}).

Combining~(\ref{eq:grid}) with the wavepacket normalization, we obtain the rotationally invariant measure on $\sph^9$ for both the incoming and outgoing gravitons. The rank spacing is kinematical. That the amplitude supplies precisely the required weight is a dynamical result.

\paragraph{A common basis for the graviton polarizations.}
A graviton moving along $\Omega$ has a symmetric traceless polarization tensor in the nine-dimensional plane perpendicular to $\Omega$. We rotate the tenth spatial axis $e_{10}$ into $\Omega$ in the plane they span and apply the same rotation to both indices of the light-cone polarization tensor. For the second graviton we rotate $e_{10}$ into $-\Omega$.

To treat all polarizations at once, we use the 32 normalized supercharges $\theta^{\rm cm}$ and $\gamma(\mathbf n)\eta$ of Section~\ref{sec:pol} to define a common basis for the incoming and outgoing states. The orthogonal transformation from the individual fermions $\theta^{(1)},\theta^{(2)}$ to these charges is
\begin{equation}
 \mathsf W(\Omega)=
 \begin{pmatrix} c\,\one & d\,\one\\ d\,\gamma(\mathbf n)&-c\,\gamma(\mathbf n)\end{pmatrix},
 \qquad c^2=(1+q)/2,\quad d^2=(1-q)/2,\quad c,d>0 .
 \label{eq:rotframe}
\end{equation}
Since $q=e_{10}\cdot\Omega$, the square roots $c,d$ of the longitudinal momentum fractions are precisely the cosine and sine of half the angle between $e_{10}$ and $\Omega$, as required for the spinor representation of this rotation. The first block column of~(\ref{eq:rotframe}) gives the corresponding rotated spinor basis. Replacing $\Omega$ by $-\Omega$ interchanges $c$ and $d$ and reverses $\mathbf n$, giving the second column. A single $\spin(10)$ rotation of the common supercharges thus induces the appropriate $SO(9)$ little-group rotations on both gravitons~\cite[Sec.~S5.2]{companion}.

In particular, the change between the incoming and outgoing relative fermion bases is precisely the rotation $\gamma(\mathbf n')\gamma(\mathbf n)$ whose action on states gives $U(\mathbf n',\mathbf n)$ in Section~\ref{sec:pol}. Thus in the common basis the polarization factor reduces to the identity, as required by supersymmetry. The polarization dependence of the amplitude is then simply the inner product of the incoming and outgoing wave functions $\Psi_{\rm in}(\Omega)$ and $\Psi_{\rm out}(\Omega')$, invariant under a common spatial rotation.

\begin{samepage}
Combining this overlap with the angular measure obtained from~(\ref{eq:grid}) gives the complete leading amplitude
\begin{equation}
 \boxed{\displaystyle
 \lim_{N\to\infty}\lim_{s\to0^+}
 \frac{\langle\Psi_{\rm out},(S-\one)\Psi_{\rm in}\rangle}{\ii s^{9/2}}
 =\frac{1}{53760}\int_{\sph^9\times\sph^9}
 \frac{\dd\Omega'_9\,\dd\Omega_9}{|\sph^8|^2}\,
 \frac{\Psi_{\rm out}(\Omega')^\dagger\Psi_{\rm in}(\Omega)}
 {1-(\Omega'\cdot\Omega)^2} .}
 \label{eq:polarizedlimit}
\end{equation}
\end{samepage}
The right-hand side of~(\ref{eq:polarizedlimit}) is precisely the result of tree-level graviton scattering in noncompact eleven-dimensional supergravity. The BFSS conjecture, however, requires us to reverse the order of limits in~(\ref{eq:polarizedlimit}). Whether the two limits commute remains open, as we discuss in \hyperref[par:decomp]{Section~\ref*{sec:discussion}}.

\section{Discussion}\label{sec:discussion}
It is remarkable that the configurations responsible for constituent exchange are those in which the separation between the two daughter gravitons is comparable to the incident wavelength. Thus, even at arbitrarily low energies, we probe the internal structure of the scattering gravitons. Nevertheless, we recover a description in terms of pointlike gravitons with local interactions governed by a single universal gravitational coupling. The emergence of locality is particularly striking given the gapless continuum of Matrix theory, as supersymmetry and factorization on the graviton poles alone would allow nonlocal contributions at the same order in energy.

Taking $N$ large\phantomsection\label{par:decomp} after calculating the leading low-energy amplitude, we recover full spatial rotational invariance. However, the BFSS conjecture requires us to take these limits in the opposite order~\cite[eqs.~(2.9)--(2.10)]{tw}. Do the two limits commute? At fixed longitudinal momentum fraction $\alpha=a/N$, the transverse momentum is $p_\perp=\sqrt{\alpha(1-\alpha)s}$. The transverse wavelength thus diverges as $s\to0$ at fixed rank, but stays finite as we decompactify at fixed $s$. Even if the size of a rank-$a$ graviton grows only as $a^{1/9}\ell_{11}$, the smaller of the two estimates discussed by Polchinski~\cite[Sec.~7]{polchinski}, it eventually exceeds this wavelength.

However, one lesson of our calculation is that the geometrical size of a graviton alone need not determine the validity of a local gravitational description. Both the large momentum fluctuations of its constituents and the gapless continuum of internal excitations turn out to have a much smaller effect on the scattering amplitude than one might naively expect. In the decompactification limit, however, even the typical size of the graviton may exceed the incident wavelength, whereas at fixed rank we have been probing the tails of its wave function. Whether the same mechanisms suffice to recover local gravitational interactions in the decompactification limit remains an open question.

More generally, given that the internal structure of the graviton plays an essential role in low-energy scattering, at what energy and by what mechanism does it lead to departures from the local gravitational description? We will continue our study of graviton scattering in a forthcoming paper~\cite{forthcoming}.

\acknowledgments
\addcontentsline{toc}{section}{Acknowledgments}
The author is supported by a Subatomic Physics Discovery Grant from the Natural Sciences and Engineering Research Council of Canada (NSERC). The author also gratefully acknowledges support through Anthropic's Claude Team plan for scientists and OpenAI's ChatGPT for Academic Researchers program.

\paragraph{Use of artificial intelligence.}\label{sec:ai}
I posed the scattering problem and carried out the analysis in collaboration with OpenAI Astra, which also assisted with the calculations and the initial draft. I developed the physical understanding of the results and shaped the organization and narrative of the paper. I take responsibility for the scientific content and the final manuscript.

\appendix
\section{The Born--Oppenheimer expansion for two scattering gravitons}\label{app:shell}
As we saw in Section~\ref{sec:estimates}, the motion of the constituents can produce a current larger than the splitting current. We first explain why the required dressing of the scattering states remains small. We then allow the sizes of the gravitons to grow with their separation $R$. Our main result is~(\ref{eq:outer}), which shows why constituent exchange requires the three-graviton description of Section~\ref{sec:propagator}.

\begingroup\linespread{1}\selectfont
\paragraph{Dressing the scattering states.}\label{par:firstvirtual}
Let $b_{(1)}$ and $b_{(2)}$ be the internal bound states of the two gravitons and $\Phi$ the leading Born--Oppenheimer ground state of the connecting strings. Before imposing the cutoff we write~(\ref{eq:channelmap}) as
\begin{equation}
 \widetilde J_c[f_c]=\Phi\big(b_{(1)}\otimes b_{(2)}\otimes f_c+h[f_c]\big)+J^{\mathrm{exc}}[f_c],\qquad
 \Phi^\dagger J^{\mathrm{exc}}[f_c]=0 .
\end{equation}
Here $h$ dresses the gravitons with the strings in their ground state and $J^{\mathrm{exc}}$ describes virtual string excitations. We retain the dependence of $\Phi$ on the positions of the endpoints, since the internal radius $\rho$ can grow proportionally to $R$.

For commuting internal matrices the oscillator supercharge annihilates $\Phi$. Since each $Y_i$ can be diagonalized separately, this also accounts for the term linear in $Y$ in~(\ref{eq:chargeblocks}). The first nonvanishing interior current is of order $R^{-1}$ and lies entirely in the excited string sector (Section~S2.2 of~\cite{companion}). Inverting the fast supercharge thus gives a correction of order $R^{-3/2}$ to the wave function.

\phantomsection\label{par:internalmotion}For example, displacing an endpoint along the string changes the width of its Gaussian ground state. Differentiating with respect to this displacement gives a two-boson excitation in the current at order $R^{-1}$. Inverting the fast supercharge converts one of the bosons into a fermion. At order $R^{-3/2}$ the internal supercharge acting on this correction gives the term in the current proportional to the internal momentum. The boson--fermion pair costs an energy $\Delta=2R/\sqrt{\mu_{ab}}$, so dividing by $\sqrt{\Delta}$ in~(\ref{eq:row}) gives a small dressing even when the current is large (Section~S2.4 of~\cite{companion}).

Even when both gravitons are internally excited, the gapless continuum enhances the dressing by at most one power of the internal radius. With the strings unexcited, the internal supercharges $D_{(1)}$ and $D_{(2)}$ anticommute, so the excitation energies add. For a component $f\otimes g$ of the current with $f$ orthogonal to its bound state, the two spectral measures give
\begin{equation}
 \norm{D_b^{-1}(f\otimes g)}^2
 =\int\frac{\dd\mu_f(E_1)\dd\mu_g(E_2)}{E_1+E_2}
 \le \norm{D_{(1)}^{-1}f}^2\,\norm g^2 .
 \label{eq:twointernal}
\end{equation}
For a product source it thus suffices to control the inverse on one graviton. As we saw in Section~\ref{sec:dressing}, at internal separation $\rho$ the characteristic excitation energy is of order $1/\rho^2$, so the inverse supercharge can enhance the dressing by a factor of order $\rho$. For a general source we use the weighted estimate in Eq.~(S2.2) of~\cite{companion} on the product of the two internal spaces.

\paragraph{The effective interaction between the gravitons.}\label{deriv:parallel}
We next project the current onto the two bound states to determine whether dressing the gravitons changes their relative motion. At fixed internal size the momentum-dependent terms through $R^{-5}$ amount to the radial shift $\delta r=N/(2r^2)$ of Section~\ref{sec:boundprojection}. This shift produces no scattering by itself, but the associated phase matters in Appendix~\ref{app:osc}.

To test for an additional interaction, we use the same dressing for all sixteen supercharges. If $c_v$ is the first correction to the free supercharge $q_v$ after the shift, $\{q_v,c_v\}$ must be independent of the unit spinor $v$, since $D_v^2=H$. Through $R^{-5}$ a derivative-free correction could contain only one or three relative fermions. Neither possibility is compatible with this test and the symmetries of the Hamiltonian (Sections~S2.2, S2.3 and S2.6 of~\cite{companion}).

\paragraph{The range of validity of the expansion.}
We now sum over the internal sizes of the two gravitons at separation $R\sim L$. At fixed rank the large-distance tail is accounted for by configurations of widely separated daughter gravitons~\cite[Props.~6.3 and 6.5]{zero}. For two daughters the relative wave function falls off as $|z|^{-9}$ by~(\ref{eq:tail}). Integrating its square over $\rho<|z|<2\rho$ in nine dimensions gives a norm of order $\rho^{-9/2}$ (Section~S1.4 of~\cite{companion}).

Internal momenta and commutators acting on this tail cost at most a factor of order $\sqrt\rho$ by the bound-state equation. Since the fast charge annihilates the displaced ground state for commuting matrices, its first nonzero correction involves a commutator. Replacing two internal coordinates by their commutator gains a factor $\sqrt\rho/\rho^2=\rho^{-3/2}$, enough to compensate for the inverse internal supercharge. In Section~S2.5 of~\cite{companion} we show that this gain persists through the required orders of the expansion.

We continue the expansion until the first omitted term in the interior current at fixed internal size is of order $R^{-6}$. On each shell $\rho\le w<2\rho$ of the combined internal radius $w$ we expand in $\sqrt{\rho/R}$. Combining the preceding estimates gives the scaling
\[
 \underbrace{\rho^{-9/2}}_{\text{bound-state tail}}\quad
 \underbrace{\sqrt\rho}_{\text{supercharge}}\quad
 \underbrace{\rho^{-3/2}}_{\text{commutator}}\quad
 \underbrace{(\rho/L)^6}_{\text{remainder}}
 =L^{-6}\sqrt\rho .
\]
For a normalized wavepacket $u_L$ supported at $R\sim L$ with three bounded derivatives in $x_{\rm rel}/L$, the interior current on each shell thus has norm at most $C_N L^{-6}\sqrt\rho$. Summing the squares for $\rho=1,2,4,\ldots$ up to $\eta L$ gives at most $C_N L^{-12}(1+\eta L)$. Including the splitting current at $\rho\sim L$, we obtain at fixed rank
\begin{equation}
 \norm{\mathcal F_c u_L}\lesssim_N L^{-11/2},\qquad
 \norm{\one_{w<\eta L}\mathcal F_c u_L}
   \lesssim_N L^{-11/2}(\sqrt{\eta}+L^{-1/2}) .
 \label{eq:outer}
\end{equation}
Here $\mathcal F_c$ is the current of~(\ref{eq:source}) in channel $c=(a,b)$, and $\one_{w<\eta L}$ restricts $w=\sqrt{w_1^2+w_2^2}$ to be less than $\eta L$. The implicit constant can depend on $N=a+b$. For the derivation see~\cite[Sec.~S2.5, Eqs.~(S2.22)--(S2.23)]{companion}.

The first bound limits the full current to the order of the splitting current. Taking $L$ large and then $\eta$ small in the second bound shows that only configurations with a daughter separation of order $L$ can contribute at this order.

\section{The long-range force between two gravitons}\label{app:osc}
We now return to elastic scattering of a D0-brane from a rank-$a$ graviton. Here the separation of the scattering amplitude into a direct interaction and constituent exchange (Fig.~\ref{fig:elastic}(a,b)) depends on how we dress the asymptotic states\footnote{Qi~\cite[App.~E.5.1]{tail} calculated both contributions for ranks $(2,1)$.}. We verify that the dressing constructed in Section~\ref{sec:estimates} for constituent exchange reproduces the $v^4/r^7$ interaction used in Section~\ref{sec:elastic}, including its normalization. We then outline how to recover the full leading elastic amplitude for arbitrary ranks (Section~\ref{sec:distribution}).

\paragraph{The direct interaction.}\label{deriv:directforce}
We suppress the channel index $c=(a,1)$ on the map $J$ and the current $\mathcal F=DJ-Jq$ of Section~\ref{sec:currents}. Combining the two signs of the supercharge in the first term of~(\ref{eq:transition}) gives $\mathbb T_{\mathrm{dir}}=qJ^\dagger\mathcal F+J^\dagger\mathcal F q$. Expanding the current and using $D^2=H$ gives
\begin{equation}
 \mathbb T_{\mathrm{dir}}(\mathbf p',\mathbf p)=\left[J^\dagger HJ-J^\dagger Jq^2-\mathcal F^\dagger\mathcal F\right]_{\mathbf p',\mathbf p} ,
 \label{eq:K}
\end{equation}
where $q^2$ is the free two-graviton Hamiltonian.

\phantomsection\label{deriv:forcepower}In Section~\ref{sec:elastic} we combined amplitudes at different incident energies for the same momentum transfer $\mathbf Q=\mathbf p'-\mathbf p$. This subtraction removes terms constant or linear in the energy. Indeed, only even powers of $\bar{\mathbf p}=(\mathbf p+\mathbf p')/2$ survive in the ordinary trace, since $\bar{\mathbf p}\cdot\mathbf Q=0$. As $|\bar{\mathbf p}|^2=p^2-Q^2/4$, the first term that survives the subtraction is quartic in the velocity. At the order of interest, higher powers and the quartic part of $\mathcal F^\dagger\mathcal F$ are suppressed (Section~S3.3 of~\cite{companion}).

\paragraph{The coefficient of the $v^4/r^7$ interaction.}\label{deriv:dressingforce}
At this order the first two terms in~(\ref{eq:K}) measure the change in the energy of the connecting strings as the two gravitons move past each other. At fixed internal size all $a$ strings have the same length $r$ to leading order. Resolving an internal displacement or momentum costs additional powers of $1/R$. The bounds of Appendix~\ref{app:shell} control the contribution from larger internal sizes. This leaves the familiar one-loop calculation~\cite{bfss,tvr,dkps,becker}.

We follow the connecting strings along a straight trajectory of impact parameter $b_\perp$ and relative speed $v$. Measuring time from closest approach, we write $\tau=vt/b_\perp$ and $w=r/b_\perp=\sqrt{1+\tau^2}$. In the instantaneous oscillator basis we expand the wave function as $|0\rangle+\ii\epsilon\boldsymbol v+\epsilon^2\boldsymbol z+\cdots$, where $\epsilon=v/b_\perp^2$ and $|0\rangle$ is the ground state. Projecting the second-order equation onto $|0\rangle$ fixes the first-order phase $\epsilon v_0$, where $v_0$ is the ground-state component of $\boldsymbol v$. Choosing the phase to vanish at infinity, we obtain~\cite[Eq.~(S3.10d)]{companion}
\[
 \frac{\dd v_0}{\dd\tau}=\frac{a}{w^3}-\frac{3a}{2w^5},\qquad
 v_0=-\frac{a\tau}{2w^3}.
\]
For radial velocity $v_r=v\tau/w$ and reduced mass $\mu=a/(a+1)$, the radial shift $\delta r=(a+1)/(2r^2)$ of Section~\ref{sec:boundprojection} changes the incident phase by~\cite[Sec.~S2.6]{companion}
\[
 -\mu v_r\,\delta r=-\frac{av\tau}{2b_\perp^2 w^3}=\epsilon v_0 .
\]
Although the shift produces no scattering by itself, the phase must multiply the entire wave function, including its excited string components. Omitting it would give a spurious contribution proportional to $a^2$.

The equation of motion allows us to express the fourth-order energy $b_\perp\epsilon^4 E_4$ in terms of the first two corrections to the wave function~\cite[Eq.~(S3.11)]{companion}. We find
\[
 E_4=\boldsymbol v^{\mathsf T}W\boldsymbol v
     -\boldsymbol z^{\mathsf T}H_w\boldsymbol z
     -\frac{\dd}{\dd\tau}(\boldsymbol v^{\mathsf T}\boldsymbol z).
\]
As the line joining the gravitons rotates, Gauss' law requires a correction $\epsilon^2 W$ to the kinetic energy in units of $b_\perp$. The first term is the matrix element of $W$ in the first-order correction to the wave function. The second is the energy shift due to virtual excitations of the strings. We evaluate it by dividing each squared transition matrix element by the corresponding excitation energy of the oscillator Hamiltonian $H_w$, also in units of $b_\perp$. The last term integrates to zero along the trajectory.

Summing over the bosonic and fermionic excitations gives a term proportional to $w^{-7}$ up to total derivatives, which vanish between states of equal energy~\cite[Eq.~(S3.12)]{companion}. With the phase included, all terms nonlinear in $a$ drop out of the integral along the trajectory. To read off the coefficient of $w^{-7}$ we compare
\[
 \int_{-\infty}^{\infty} E_4\,\dd\tau=-a,\qquad
 \int_{-\infty}^{\infty}\frac{\dd\tau}{(1+\tau^2)^{7/2}}=\frac{16}{15}.
\]
The coefficient per string is thus $-15/16$. Since $b_\perp\epsilon^4/w^7=v^4/r^7$, the $a$ strings together contribute $-15a v^4/(16r^7)$. Writing $r=R/\sqrt\mu$ and $v=|\bar{\mathbf p}|/\sqrt\mu$, we use $\widehat{R^{-7}}=32\pi^4/(15Q^2)$ to obtain
\begin{equation}
 -\frac{15a}{16}\frac{(|\bar{\mathbf p}|/\sqrt\mu)^4}{(R/\sqrt\mu)^7}
 \quad\longleftrightarrow\quad
 C_{a1}\frac{|\bar{\mathbf p}|^4}{Q^2},\qquad C_{a1}=-2\pi^4 a\mu^{3/2}.
 \label{eq:potential}
\end{equation}
This is precisely the coefficient used in Section~\ref{sec:elastic} to fix the strength of D0-brane emission. Spectator independence allows us to use the same coupling in inelastic scattering. For two composite gravitons of ranks $A,B$, the same calculation gives $-15AB/16$ multiplying $v^4/r^7$, since each of the $AB$ connecting strings makes the same contribution (Section~S3.5 of~\cite{companion}).

\paragraph{Recovering the full elastic amplitude.}\label{deriv:elasticlimit}
The subtraction in Section~\ref{sec:elastic} also removes terms that could contribute to the full elastic amplitude in Section~\ref{sec:distribution}. To recover them we use the Ward identity relating the ordinary trace to the supertrace. For unequal ranks the direct interaction contains too few relative fermions to contribute to the supertrace. Constituent exchange thus determines the higher partial waves of the supertrace.

We subtract the prediction~(\ref{eq:mainamplitude}) from both traces and divide by $e=p^2$. The remainders $\delta\ord$ and $\delta\partr$ obey $y^4\delta\ord=(1-y)^4\delta\partr$, where $y=(1-x)/2$. In the supertrace only the three undetermined partial waves remain. In the ordinary trace we eliminate the unknown direct terms by taking the second energy derivative of $e\,\delta\ord$ at fixed momentum transfer. The Ward identity then gives differential equations for the energy dependence of the three undetermined partial waves. Any nonzero homogeneous solution would grow at least as $1/e$ as $e\to0$. However, our estimates of the bound-state and continuum contributions to the propagator allow the rescaled supertrace to grow at most as $1/\sqrt e$.

For identical gravitons, symmetrizing the final state brings the direct interaction into the supertrace as well. Exchange symmetry now supplies a second constraint, since we can perform the subtraction for either assignment of the outgoing momenta. The low-energy bounds again exclude the remaining ambiguity. This fixes the full leading elastic amplitude in both cases. Section~S3.5 of~\cite{companion} gives the derivation for smooth wavepackets, including the forward and backward directions.

\section{The range of constituent exchange and the contact interaction}\label{app:propagation}
We explain why the three-graviton description of Section~\ref{sec:propagator} applies even to the continuum contribution to the quadrupole in Section~\ref{sec:singlegraviton}. We then show why the fusion vertex and the full contact interaction are local.

\paragraph{The centrifugal barrier.}\label{deriv:range}
For $\ell\ge3$, constituent exchange is dominated by separations of order the incident wavelength $1/p_0$, as argued in Section~\ref{sec:scales}. Write $(F_c)_L$ for the current (\ref{eq:scaled}) on a shell $R\sim L$ and $\sigma=p_0L$. At small $\sigma$ a regular partial wave starts at $\sigma^\ell$. The projector $\Pi_\pm$ can lower the degree by one since $q/|q|$ is linear in the momentum direction. The volume and current in (\ref{eq:scaled}) and (\ref{eq:outer}) supply $\sigma^{9/2-11/2}$, leaving $\sigma^{\ell-2}$. At large $\sigma$ each derivative with respect to $x_{\rm rel}/L$ costs a factor of order $p_0L=\sigma$. The three derivatives allowed in~(\ref{eq:outer}) and the transit time of order $\sigma$ in scaled units give a bound of order $\sigma^{-11/2+3+1}=\sigma^{-3/2}$ (Section~S1.5 of~\cite{companion}). Thus for $\ell\ge3$
\begin{equation}
 \int\dd\tau\,\norm{(F_c)_L(\tau)}\lesssim_N
                   \min(\sigma,\sigma^{-3/2}) .
 \label{eq:shell}
\end{equation}
By~(\ref{eq:outer}), at least one graviton must also have an internal radius comparable to $L\sim1/p_0$ to contribute at this order.

\paragraph{The continuum in the quadrupole.}\label{deriv:quadrupole}
For $\ell=2$ the centrifugal barrier alone gives a constant bound on each shell at small $\sigma$. Summing over shells would then give a logarithm on each external leg. The key to the direct calculation in Section~\ref{sec:singlegraviton} is to project out the rank-$N$ bound state before estimating propagation through the continuum.

We apply the estimate of Section~\ref{sec:dressing} to the full rank-$N$ system. For a current localized at separation $L$, applying the inverse supercharge on the continuum increases the norm by at most a factor of order $L$. Integrating the propagator~(\ref{eq:retarded}) by parts in rescaled time brings down a factor of $p_0D^{-1}$, giving a suppression of order $p_0L$. We can propagate either current, so we use this gain at the smaller of the two separations. For $p_0L=2^{-i}$ and $p_0L'=2^{-j}$ the resulting bound $2^{-\max(i,j)}$ is summable over $i,j\ge0$. Short distances are thus suppressed even in the continuum contribution to the quadrupole.

\paragraph{From the physical current to fusion.}\label{deriv:comparison}
To justify~(\ref{eq:surface}) we compare the physical current with the effective three-graviton current at separations of order $1/p_0$. The component of the interior current in the string ground state is at most of order $R^{-6}$, smaller than the splitting current of order $R^{-11/2}$~\cite[Eq.~(S2.22)]{companion}. The component involving excited strings can be as large as the splitting current, but the large excitation gap suppresses its propagation (Section~S2.7 of~\cite{companion}).

A small difference $Z_c$ between the wave functions can give a large current $\LL Z_c$, but propagating it returns just $Z_c$ up to a phase, by~(\ref{eq:graphZ}). For $\ell\ge3$ the bound~(\ref{eq:shell}) on the outgoing current then makes the contribution of this difference negligible. For the continuum part of the quadrupole we first restrict both separations to a finite range in units of the wavelength and use the bounds on propagation between shells to remove this restriction. In both cases we recover the overlap of the restored incoming tail with the outgoing splitting current (Sections~S1.5 and S4.5 of~\cite{companion}).

\phantomsection\label{deriv:pair}To see why the fusion vertex is local, recall that the momentum-space tail is proportional to $Y(\widehat{\boldsymbol{\xi}})$, with $\boldsymbol{\xi}$ the relative momentum of the daughters. Acting with their supercharge supplies two factors of $\gamma(\boldsymbol{\xi})$, one from the charge and one from contracting the relative fermion with the polarization tensor. Their product $|\boldsymbol{\xi}|^2$ cancels the angular denominator. The current~(\ref{eq:dipole}) is thus linear in $\boldsymbol{\xi}$, the Fourier transform of a derivative of a delta function~\cite[Sec.~3.1]{ly}.
\phantomsection\label{deriv:contacttraces}Consequently the contact term $d_f^\dagger d_i$ in~(\ref{eq:deficit}) is quadratic in the external momenta. In both polarization traces the angular dependence is proportional to $\boldsymbol{\xi}_f\cdot\boldsymbol{\xi}_i$, linear in $x$ by~(\ref{eq:internalmom}). It thus drops out of the partial waves used in Section~\ref{sec:ward} (Section~S1.5 of~\cite{companion}).

\paragraph{Locality of the full contact interaction.}\label{deriv:locality}
We now subtract the three exchanges of Section~\ref{sec:singlegraviton} from the full amplitude~(\ref{eq:mainamplitude}) at order $p^2$. As we saw there, $p^8 U$ is polynomial in the momenta. The only possible denominators are thus $p^2$ and $p^2(1\mp Z)$, and we have already matched the $1/p^2$ term to the single graviton. It remains to check the residues of the two constituent exchanges for arbitrary polarizations.

Since both poles lie outside the physical region for inelastic scattering, we evaluate the residues algebraically at complex momenta. At either exchange pole, $h=0$ and (\ref{eq:internalmom}) gives $\boldsymbol{\xi}_i^2=\boldsymbol{\xi}_f^2=0$. The linearity of the current implies that $q_v(\boldsymbol{\xi})Y(\boldsymbol{\xi})$ contains a factor of $\boldsymbol{\xi}^2$, where $Y(\boldsymbol{\xi})=\xi_m\xi_n|mn\rangle$. Thus the internal supercharge annihilates each vertex at the pole. Since the rotation of Section~\ref{sec:exchange} preserves the total supercharge, the residue obeys the Ward identities for the external gravitons alone. By Section~\ref{sec:pol} it is proportional to $U$. Its ordinary trace fixes the coefficient since $W(x)$ is nonzero at either pole in inelastic scattering, and we matched precisely these traces in~(\ref{eq:poles}).

\begingroup\interlinepenalty=10000 All three denominators therefore divide out of the difference. This is a statement about the rational function we obtained at leading order and requires no assumption of analyticity of the exact BFSS amplitude~\cite[Sec.~S4.5]{companion}. By homogeneity the remaining polynomial is quadratic in the momenta. It describes a local interaction with two derivatives. A quadrupole in both the incoming and outgoing states would require two powers of $\mathbf p$ and two of $\mathbf p'$. The contact interaction therefore does not contribute to the quadrupole.\par\endgroup

\par\endgroup
\phantomsection

\end{document}